\documentclass[twocolumn,nofootinbib]{revtex4-2}
\usepackage{graphicx}
\usepackage{mathtools}
\usepackage{algorithm}
\usepackage{algpseudocode}
\floatname{algorithm}{Pseudocode}

\expandafter\let\csname equation*\endcsname\relax
\expandafter\let\csname endequation*\endcsname\relax
\usepackage{amsmath}
\usepackage{amssymb}
\usepackage{bbm}
\usepackage{color}
\usepackage{bm}
\usepackage{float}
\usepackage{braket}
\usepackage[caption=false, labelformat=simple, subrefformat=simple]{subfig}
\usepackage[dvipsnames]{xcolor}
\usepackage{bbold}
\usepackage{dsfont}
\usepackage{tikz}
\usetikzlibrary{arrows.meta,backgrounds,fit,positioning,shapes.geometric}
\usepackage{enumitem}

\usepackage{hyperref}
\hypersetup{hidelinks}

\makeatletter
\def\urlprefix\url#1{\@ifnextchar.{\@gobble}{}}
\makeatother

\AtBeginDocument{%
  \providecommand{\eprint}[2][]{}%
  \renewcommand{\eprint}[2][]{\href{https://arxiv.org/abs/#2}{arXiv:#2}}}

\makeatletter
\renewcommand{\thesubsection}{\thesection.\alph{subsection}}
\renewcommand{\p@subsection}{}
\renewcommand{\p@subsubsection}{}
\makeatother

\tikzset{
    neuron/.style={circle, draw, thick, minimum size=1cm, font=\large},
    edge/.style={thick},
    wlabel/.style={font=\small, fill=white, inner sep=1pt},
    group/.style={draw, thick, dashed, rounded corners=10pt},
    dummy/.style={thick, dashed},
    dummynode/.style={neuron, dashed},
}

\tikzset{redge/.style={edge, draw=black!35}}   %

\providecolor{cMone}{RGB}{0,114,178}    %
\providecolor{cMtwo}{RGB}{213,94,0}     %
\providecolor{cMthree}{RGB}{0,158,115}  %
\providecolor{cMmone}{RGB}{204,121,167} %
\providecolor{cMm}{RGB}{230,159,0}      %
\providecolor{cR}{RGB}{120,120,120}     %

\providecolor{cMone}{RGB}{0,114,178}    %
\providecolor{cMtwo}{RGB}{213,94,0}     %
\providecolor{cMthree}{RGB}{0,158,115}  %
\providecolor{cMmone}{RGB}{204,121,167} %
\providecolor{cMm}{RGB}{230,159,0}      %
\providecolor{cR}{RGB}{120,120,120}     %

\colorlet{cForest}{cMone}   %
\colorlet{cFVS}{cMtwo}      %
\colorlet{cBoxB}{cMm}       %
\colorlet{cBoxD}{cMm}       %
\definecolor{cSeqA}{RGB}{203,24,29}   %
\definecolor{cSeqB}{HTML}{029E73}
\definecolor{cSeqC}{RGB}{103,0,31}    %
\definecolor{cSeqD}{RGB}{153,153,51}  %
\colorlet{cFA}{cSeqA}      %
\colorlet{cIdeal}{cSeqB}   %
\colorlet{cMPS}{cSeqC}     %
\colorlet{cHW}{cSeqD}      %

\def\boxbot{0.22}
\def\boxgap{0.4}

\def\IQPnodes{0/{(-1.7, 0.9)}/left/fnode,  1/{(-1.0, 0)}/left/fnode,
              2/{(-1.7,-0.9)}/left/fnode,  3/{(0, 0.6)}/above/gnode,
              4/{(0,-0.6)}/below/gnode,    5/{(1.7, 0.9)}/right/fnode,
              6/{(1.0, 0)}/right/fnode,    7/{(1.7,-0.9)}/right/fnode}
\def\IQPyscale{1.25}
\newcommand{\IQPgraph}[5]{%
  \begin{scope}[shift={#1}, xscale=#2, yscale=\IQPyscale*#2]
    \foreach \j/\p/\side/\sty in \IQPnodes
        \node[#4, minimum size=#3] (s\j) at \p {};
    \draw[#5] (s0)--(s1) (s1)--(s2) (s5)--(s6) (s6)--(s7)
              (s3)--(s4) (s1)--(s4) (s2)--(s4) (s3)--(s5) (s3)--(s6);
  \end{scope}}

\tikzset{
    root/.style={regular polygon, regular polygon sides=3, draw, thick,
                 minimum size=1.3cm, inner sep=0pt, font=\large},
}

\algrenewcommand{\algorithmiccomment}[1]{\hskip 2em $\triangleright$ #1}

 \usepackage[inner=2.7cm, outer=2cm, bottom=2cm, top=3cm]{geometry}

\newcommand{\XEB}[0]{\mathrm{XEB}}
\newtheorem{lemma}{Lemma}
\newtheorem{theorem}{Theorem}
\newcommand\numberthis{\addtocounter{equation}{1}\tag{\theequation}}

\DeclareMathOperator{\RZ}{R_z}
\newcommand\restr[2]{\ensuremath{\left.#1\right|_{#2}}}

\makeatletter
\newcommand{\minititle}[1]{%
  \par\addvspace{\medskipamount}%
  \noindent{\normalfont\bfseries #1}\par\nobreak
  \addvspace{\smallskipamount}%
  \@afterindentfalse\@afterheading}
\makeatother

\newtheorem{example}{Example}[section]
\algnewcommand\algorithmicinput{\textbf{Input:}}
\algnewcommand\algorithmicoutput{\textbf{Output:}}

\algnewcommand\Input{\item[\algorithmicinput]}
\algnewcommand\Output{\item[\algorithmicoutput]}
\algnewcommand\Phase[1]{\item[\textit{#1}]}

\definecolor{cMone}{RGB}{0,114,178}     %
\definecolor{cMtwo}{RGB}{213,94,0}      %
\definecolor{cMthree}{RGB}{0,158,115}   %
\definecolor{cR}{RGB}{120,120,120}      %

\definecolor{cMmone}{RGB}{204,121,167}   %
\definecolor{cMm}{RGB}{230,159,0}        %

\tikzset{
    setnode/.style={neuron, draw=#1, fill=#1!15},
    rootnode/.style={regular polygon, regular polygon sides=3, draw=#1,
                     fill=#1!15, thick, minimum size=1.3cm, inner sep=0pt,
                     font=\large},
}

\tikzset{
    m1node/.style={neuron, draw=cMone, fill=cMone!15},
    m2node/.style={neuron, draw=cMtwo, fill=cMtwo!15},
    m3node/.style={neuron, draw=cMthree, fill=cMthree!15},
    rnode/.style={neuron, draw=cR, fill=cR!10},
    nestedge/.style={edge, draw=cMtwo},          %
    otheredge/.style={edge, draw=cR!70},
}



\begin{document}

\title{Raising the Bar for IQP-based Experimental Quantum Advantage}

\author{Mario Ponce\textsuperscript{\normalfont{1,2}}, Afrad Basheer\textsuperscript{\normalfont{1}}, Martin Leib\textsuperscript{\normalfont{1}},  Tom Krüger\textsuperscript{\normalfont{3,6}}, Wolfgang Mauerer\textsuperscript{\normalfont{3,4}}, Olli Hirviniemi\textsuperscript{\normalfont{5}}, Thomas Cope\textsuperscript{\normalfont{1,*}}}
\address{\textsuperscript{\normalfont 1} IQM Quantum Computers, Georg-Brauchle-Ring 23-25, 80992 Munich, Germany}
\address{\textsuperscript{\normalfont 2} Department of Physics and Arnold Sommerfeld Center for Theoretical Physics, Ludwig-Maximilians-Universit\" at M\" unchen, Theresienstrasse 37, 80333 Munich, Germany}
\address{\textsuperscript{\normalfont 3} Technical University of Applied Sciences Regensburg, Seybothstr.~2, 93058 Regensburg, Germany}
\address{\textsuperscript{\normalfont 4} Siemens AG, Foundational Technologies, Friedrich-Ludwig-Bauer-Str.~3, 85748 Garching bei München, Germany}
\address{\textsuperscript{\normalfont 5} IQM Quantum Computers, Keilalahdentie 2–4,
02150 Espoo, Finland}
\address{\textsuperscript{\normalfont 6} University of the Bundeswehr Munich, Research Institute CODE, Carl-Wery-Str. 18, 81739 Munich, Germany}

\begin{abstract} 

Sparse instantaneous quantum polynomial (IQP) circuits have been proposed as a simpler, square-grid-friendly approach for demonstrating quantum advantage using the well-established linear cross-entropy benchmark (XEB). In this work, we show that this benchmark for such circuits can be practically spoofed efficiently and argue that beating the spoofer using quantum computers will require fidelities beyond state-of-the-art levels.
We also improve upon the best-known methods for computing amplitudes of sparse IQP circuits -- we calculate 54-qubit anti-concentrated IQP amplitudes in approximately 10 seconds over four 40GB GPUs. By combining this with marginal free samplers, we generate samples classically of large anti-concentrated circuits to estimate ideal XEB values without restricting to Clifford angles. Finally, we turn our attention to using peaked IQP circuits for verifiable advantage experiments. We show that identifying whether an IQP circuit's distribution is peaked on few outputs and determining those outputs are both efficient classically, restricting advantage experiments for this scenario also. We conclude that, for IQP circuits, a demonstration of quantum advantage using anti-concentrated or peaked circuits must outperform a greater variety of classical competitors, compared to general random circuits.

\end{abstract}

\date{\today}
\maketitle

\begingroup
\renewcommand{\thefootnote}{*}
\footnotetext{Corresponding author: thomas.cope@iqm.tech}
\endgroup

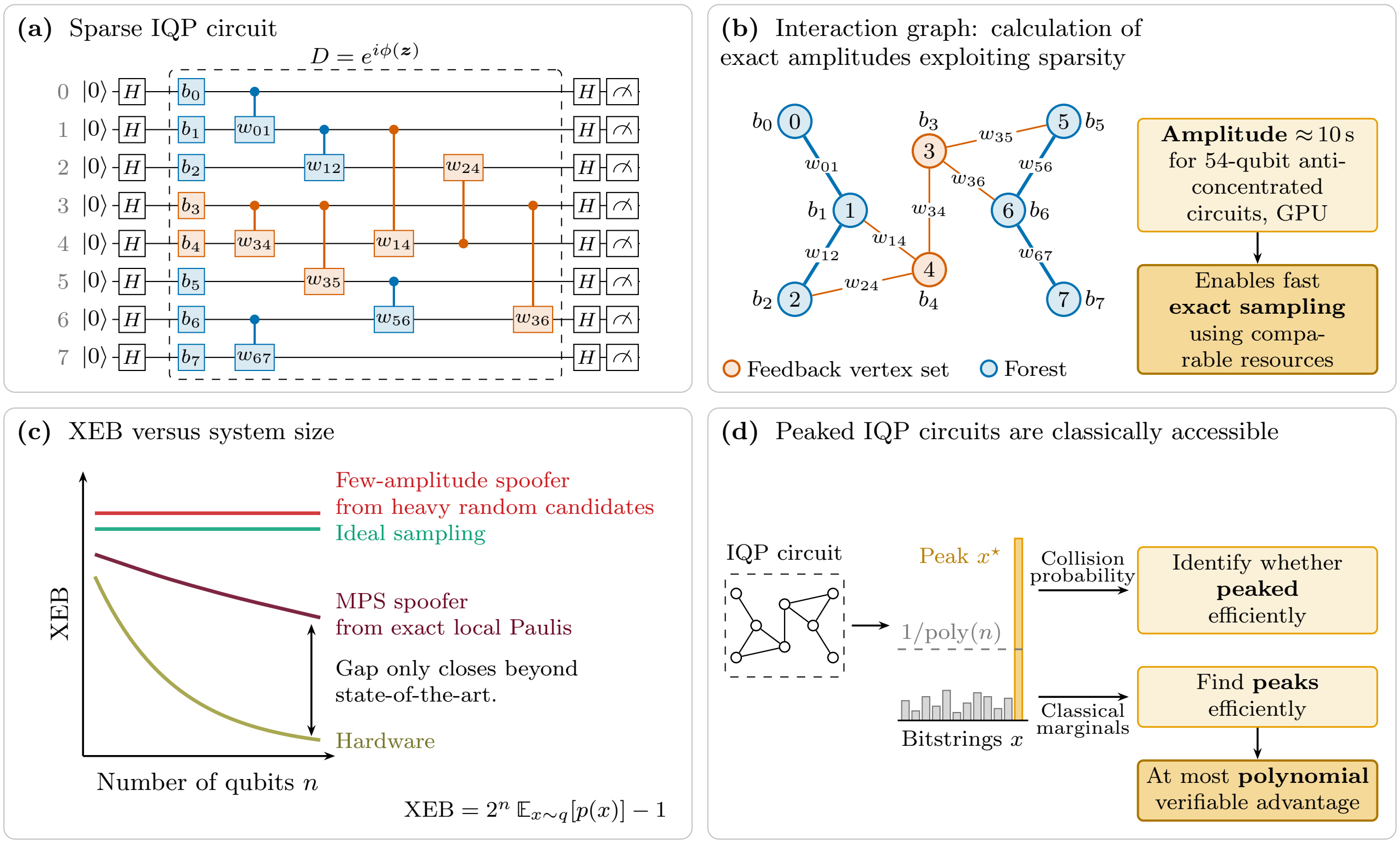
\begin{figure*}[t]
\centering
\resizebox{\textwidth}{!}{%
\begin{tikzpicture}[
    font=\small,
    >={Stealth[length=4pt]},
    panel/.style={draw=cR!45, rounded corners=4pt, line width=0.4pt},
    ptitle/.style={anchor=north west, font=\small, inner sep=0pt},
    cgate/.style={draw=black, fill=white, minimum size=0.33cm, inner sep=0.5pt,
                  font=\scriptsize},
    fgate/.style={cgate, draw=cForest, fill=cForest!15},
    rgate/.style={cgate, draw=cFVS, fill=cFVS!15},
    ctrl/.style={circle, fill=#1, inner sep=0pt, minimum size=3.5pt},
    badge/.style={rounded corners=2pt, draw=#1, fill=#1!15,
                  line width=0.6pt, align=center, inner sep=2.5pt,
                  text width=2.85cm, font=\footnotesize},
    concl/.style={badge=#1, draw=#1!75!black, fill=#1!40, line width=0.8pt},
    arr/.style={->, line width=0.7pt},
    fnode/.style={circle, draw=cForest, fill=cForest!15, thick,
                  inner sep=0pt, font=\footnotesize},
    gnode/.style={circle, draw=cFVS, fill=cFVS!15, thick,
                  inner sep=0pt, font=\footnotesize},
    gedge/.style={draw=cFVS, line width=0.6pt},
    fedge/.style={draw=cForest, line width=1.2pt},
    pnode/.style={circle, draw=black, fill=white, inner sep=0pt, line width=0.5pt},
    pedge/.style={draw=black, line width=0.45pt},
    lbl/.style={font=\footnotesize, inner sep=1pt},
    wl/.style={font=\scriptsize, fill=white, inner sep=0.6pt},
]

\draw[panel] (0,5.65) rectangle (8.7,10.55);
\node[ptitle] at (0.15,10.4) {\textbf{(a)}\; Sparse IQP circuit};
\begin{scope}[xshift=0.37cm]
\foreach \j in {0,...,7} {
    \pgfmathsetmacro{\y}{9.45-0.48*\j}
    \draw (1.0,\y) -- (7.67,\y);
    \node[left, font=\footnotesize, inner sep=1pt] (k\j) at (1.0,\y) {$\ket{0}$};
    \node[left, font=\footnotesize, inner sep=1pt, text=cR]
        at ([xshift=-2pt]k\j.west) {$\j$};
    \node[cgate, inner sep=0pt] at (1.25,\y) {$H$};
    \node[cgate, inner sep=0pt] at (7.0,\y) {$H$};
    \node[cgate, minimum width=0.4cm] at (7.45,\y) {};
    \draw[line width=0.35pt] (7.34,\y-0.06) arc (180:0:0.11);
    \draw[line width=0.35pt] (7.45,\y-0.06) -- (7.54,\y+0.09);
    \ifnum\j=3 \def\gs{rgate}\else\ifnum\j=4 \def\gs{rgate}\else
        \def\gs{fgate}\fi\fi
    \node[\gs] (b\j) at (2.0,\y) {$b_{\j}$};
}
\newcommand{\cpgate}[6]{%
    \pgfmathsetmacro{\yk}{9.45-0.48*#2}
    \pgfmathsetmacro{\yl}{9.45-0.48*#3}
    \draw[#4, line width=0.8pt] (#1,\yk) -- (#1,\yl);
    \node[ctrl=#4] at (#1,\yk) {};
    \node[#5] (w#6) at (#1,\yl) {$w_{#6}$};}
\cpgate{2.8}{0}{1}{cForest}{fgate}{01}  \cpgate{2.8}{3}{4}{cFVS}{rgate}{34}
\cpgate{2.8}{6}{7}{cForest}{fgate}{67}
\cpgate{3.68}{1}{2}{cForest}{fgate}{12} \cpgate{3.68}{3}{5}{cFVS}{rgate}{35}
\cpgate{4.56}{1}{4}{cFVS}{rgate}{14}    \cpgate{4.56}{5}{6}{cForest}{fgate}{56}
\cpgate{5.44}{4}{2}{cFVS}{rgate}{24}
\cpgate{6.32}{3}{6}{cFVS}{rgate}{36}
\begin{scope}[on background layer]
\node[draw, dashed, rounded corners=2pt, fill=white, inner sep=3pt,
      fit=(b0) (b7) (w36)] (Dbox) {};
\end{scope}
\node[font=\footnotesize, anchor=south, inner sep=2pt] at (Dbox.north)
    {$D=e^{i\phi(\boldsymbol z)}$};
\end{scope}

\draw[panel] (8.9,5.65) rectangle (17.6,10.55);
\node[ptitle, text width=8.4cm] at (9.05,10.4)
    {\textbf{(b)}\; Interaction graph: calculation of exact amplitudes
    exploiting sparsity};
\begin{scope}[shift={(11.7,7.95)}, yscale=\IQPyscale]
    \foreach \j/\p/\side/\sty in \IQPnodes
        \node[\sty, minimum size=0.42cm, label={[lbl]\side:$b_{\j}$}]
            (n\j) at \p {\j};
    \draw[gedge] (n3) -- node[wl] {$w_{34}$} (n4);
    \draw[gedge] (n1) -- node[wl] {$w_{14}$} (n4);
    \draw[gedge] (n2) -- node[wl] {$w_{24}$} (n4);
    \draw[gedge] (n3) -- node[wl] {$w_{35}$} (n5);
    \draw[gedge] (n3) -- node[wl] {$w_{36}$} (n6);
    \draw[fedge] (n0) -- node[wl] {$w_{01}$} (n1);
    \draw[fedge] (n1) -- node[wl] {$w_{12}$} (n2);
    \draw[fedge] (n5) -- node[wl] {$w_{56}$} (n6);
    \draw[fedge] (n6) -- node[wl] {$w_{67}$} (n7);
\end{scope}
\node[gnode, minimum size=0.2cm] (lg) at (9.2,5.95) {};
\node[anchor=west, font=\footnotesize, inner sep=2pt] (lgt) at (lg.east)
    {Feedback vertex set};
\node[fnode, minimum size=0.2cm, right=0.3cm of lgt] (lf) {};
\node[anchor=west, font=\footnotesize, inner sep=2pt] at (lf.east) {Forest};
\node[concl=cBoxB, anchor=south] (b3) at (15.85,5.65+\boxbot)
    {Enables fast\\ \textbf{exact sampling}\\using comparable resources};
\node[badge=cBoxB, anchor=south] (b1) at ([yshift=\boxgap cm]b3.north)
    {\textbf{Amplitude}  ${\approx}\,10$\,s\\ for 54-qubit anti-concentrated circuits, GPU};
\draw[arr] (b1.south) -- (b3.north);

\draw[panel] (0,0) rectangle (8.7,5.45);
\node[ptitle] at (0.15,5.3) {\textbf{(c)}\; XEB versus system size};
\begin{scope}[yshift=0.3cm, xshift=0.25cm, xscale=0.75]
\draw[->, line width=0.7pt] (1.0,0.75) -- (1.0,4.35);
\draw[->, line width=0.7pt] (1.0,0.75) -- (5.25,0.75);
\node[rotate=90, font=\small] at (0.6,2.55) {XEB};
\node[font=\small] at (3.1,0.4) {Number of qubits $n$};
\draw[cIdeal!85, line width=1.3pt] (1.2,3.62) -- (5.0,3.62);
\draw[cFA!85, line width=1.3pt] (1.2,3.82) -- (5.0,3.82);
\draw[cMPS!85, line width=1.3pt] plot[smooth] coordinates
    {(1.2,3.3) (2.4,3.0) (3.6,2.75) (5.0,2.5)};
\draw[cHW!85, line width=1.3pt, domain=1.2:5.0, samples=40]
    plot (\x, {0.82+2.2*exp(-(\x-1.2)/1.35)});
\node[anchor=west, font=\footnotesize, align=left, text=cFA] at (5.1,4.05)
    {Few-amplitude spoofer\\ from heavy random candidates};
\node[anchor=west, font=\footnotesize, text=cIdeal] at (5.1,3.55) {Ideal sampling};
\node[anchor=west, font=\footnotesize, align=left, text=cMPS] at (5.1,2.55)
    {MPS spoofer\\ from exact local Paulis};
\node[anchor=west, font=\footnotesize, text=cHW!75!black] at (5.1,0.95) {Hardware};
\draw[<->, line width=0.7pt] (4.85,1.0) -- (4.85,2.42);
\node[font=\footnotesize, align=left, anchor=west] at (5.1,1.7)
    {Gap only closes beyond \\state-of-the-art.};
\end{scope}
\node[font=\footnotesize, anchor=east] at (8.5,0.35)
    {$\mathrm{XEB}=2^n\,\mathbb{E}_{x\sim q}[p(x)]-1$};

\draw[panel] (8.9,0) rectangle (17.6,5.45);
\node[ptitle] at (9.05,5.3)
    {\textbf{(d)}\; Peaked IQP circuits are classically accessible};
\begin{scope}[yshift=0.1cm]
\draw[dashed, rounded corners=2pt, fill=white] (9.12,1.95) rectangle (10.62,3.25);
\node[font=\footnotesize, align=center] at (9.87,3.5) {IQP circuit};
\IQPgraph{(9.87,2.6)}{0.36}{0.13cm}{pnode}{pedge}
\draw[arr] (10.72,2.6) -- (11.2,2.6);
\def\hbase{1.4}
\foreach \h [count=\i from 0] in
    {0.25,0.12,0.30,0.18,0.38,0.10,0.22,0.35,0.30,0.15,0.28,2.3} {
    \pgfmathsetmacro{\x}{11.35+0.13*\i}
    \ifnum\i=11
        \fill[cBoxD!45, draw=cBoxD, line width=0.6pt]
            (\x,\hbase) rectangle ++(0.095,\h);
    \else
        \fill[cR!30, draw=cR, line width=0.4pt]
            (\x,\hbase) rectangle ++(0.095,\h);
    \fi
}
\draw[line width=0.6pt] (11.3,\hbase) -- (12.95,\hbase);
\node[font=\footnotesize] at (12.12,1.15) {Bitstrings $x$};
\draw[cR, dashed, line width=0.6pt] (11.3,2.3) -- (12.95,2.3);
\node[font=\footnotesize, text=cR, anchor=south west, inner sep=1pt]
    at (11.3,2.32) {$1/\mathrm{poly}(n)$};
\node[font=\footnotesize, text=cBoxD!80!black, anchor=north east]
    at (12.74,3.7) {Peak $x^\star$};
\coordinate (dstart) at (13.08,0);
\node[concl=cBoxD, anchor=south] (d3) at (15.85,\boxbot-0.1)
    {At most \textbf{polynomial}\\ verifiable advantage};
\node[badge=cBoxD, anchor=south] (d2) at ([yshift=\boxgap cm]d3.north)
    {Find \textbf{peaks}\\ efficiently};
\node[badge=cBoxD, anchor=south] (d1) at ([yshift=\boxgap cm]d2.north)
    {Identify whether \textbf{peaked}\\ efficiently};
\draw[arr, shorten >=3pt] (dstart |- d1.west) -- node[font=\scriptsize,
    align=center, above, sloped, inner sep=1.5pt, pos=0.45]
    {Collision\\[-2pt]probability} (d1.west);
\draw[arr, shorten >=3pt] (dstart |- d2.west) -- node[font=\scriptsize,
    align=center, below, inner sep=2pt, pos=0.45]
    {Classical\\[-2pt]marginals} (d2.west);
\draw[arr] (d2.south) -- (d3.north);
\end{scope}

\end{tikzpicture}%
}
\caption{(a)~A sparse IQP circuit on eight qubits: two
layers of Hadamard gates around a diagonal block $D$ of single-qubit gates
$R_Z(b_j)$ and two-qubit controlled-phase gates $CP(w_{k\ell})$ (the gate is symmetric in $k$
and $\ell$, so either qubit can carry the control). All gates in $D$ commute. (b)~The corresponding interaction
graph, with one node per qubit, the biases $b_j$ on the nodes and the
weights $w_{k\ell}$ on the edges. Removing the feedback vertex set (orange)
leaves a forest of two trees (blue); the gates in (a) are colored
accordingly. Our amplitude calculators in Sec.~\ref{sec:probcomp} exploit this sparsity, which yields
amplitudes of sparse anti-concentrated IQP circuits of up to 54 qubits in approximately 10 seconds and combined with the marginal free sampling approach of Ref.~\cite{Bravyi2022_without_marginals}, enables exact sampling of sparse IQP circuits for these sizes. (c)~Schematic behavior of the XEB with the number of qubits for the considered ensembles of anti-concentrated sparse IQP circuits in Sec.~\ref{sec:spoofers}: the hardware score decays exponentially, the efficient MPS spoofer decays more slowly, and the (inefficient) few-amplitude spoofer is consistently above the estimate of the ideal XEB, with both exhibiting constant behavior. Closing the gap to the MPS spoofer with square grid quantum devices would require
two qubit gate fidelities beyond state of the art. (d)~For peaked IQP circuits, whose
outputs concentrate on a few bitstrings, the collision probability decides
efficiently whether a circuit is peaked, and classical estimates of marginal
probabilities locate its peaks efficiently. As a consequence, these tasks are ruled out as exponential verifiable advantage candidates (Sec.~\ref{sec:verifiable}).}
\label{fig:summary}
\end{figure*}

\section{Introduction}

A central premise of quantum computing is that simulating general quantum
circuits on classical computers incurs an exponential cost. Shor's
algorithm~\cite{Shor_1997}, which factors integers in polynomial time while the
best known classical algorithms require superpolynomial time, hints at a
complexity-theoretic separation between the two models of computation. This has
motivated efforts to experimentally demonstrate that a quantum computer can perform a task
intractable for classical computers, a milestone known as \emph{quantum advantage}. However, the clearest demonstrations,
such as factoring integers relevant for cryptography, require
resources far beyond current hardware.

Attention has therefore turned to \emph{sampling problems}, which suit
near-term devices but still come with complexity-theoretic evidence of
classical hardness. Examples include random circuit sampling~\cite{Boixo_2018,Arute_2019}, boson sampling~\cite{aaronson2013computational,Zhong2020}, and sampling from instantaneous
quantum polynomial (IQP) circuits~\cite{ShepherdBremner2009,BremnerJozsaShepherd2011,IQP_Hierarchy_2016}. The
hardness arguments for these
problems~\cite{aaronson2013computational,IQP_Hierarchy_2016,Bouland2018}
concern sampling close to the ideal distribution in total variation distance,
which cannot be certified from polynomially many
samples~\cite{Hangleiter_Exponential}. Many of these experiments, therefore, rely on linear cross-entropy benchmarking (XEB)~\cite{Arute_2019,wu2021,Hangleiter_Eisert_2023,Morvan_2024,DeCross_2025},
which scores samples by their ideal output probabilities. Under suitable circuit and noise assumptions, XEB can be estimated from relatively few samples and serves as a proxy for circuit fidelity, making it a practical figure of merit for experiments. However, the XEB is not a faithful similarity metric: a high score does
not imply closeness to the ideal distribution, and the score is not maximized
by the ideal distribution, but instead by outputting only its most probable bitstrings. Furthermore, while it is believed that for sufficiently random circuits,
obtaining high XEB scores is classically hard,
this claim rests on a conjecture rather than on the hardness of sampling~\cite{Aaronson2020_spoofing},
opening the door to spoofing attacks (Sec.~\ref{sec:related}) without
contradicting sampling hardness. In particular, this does not rule out that real-life, noisy, limited-size hardware
can be outperformed by classical algorithms~\cite{Pan2022solving,Gao2024}.

Of the candidates for demonstrating advantage via sampling, IQP circuits offer a particularly experimentally friendly implementation. Their sampling hardness has been
extended to sparse, anti-concentrated circuits whose limited depth and
connectivity suit near-term hardware~\cite{bremner2017achieving}. Since parameterized IQP
circuits can be trained efficiently on classical computers, while random
instances are believed to be hard to sample from classically, quantum
generative models based on them offer a potential
advantage~\cite{Coyle2020BornSupremacy,Recioarmengol2026,Shen_2026,BalloGimbernat2026}.

This raises the question of whether sparse IQP circuits can support a sampling
advantage experiment on current hardware. XEB experiments for IQP-type circuits have already been
run on an error-detected logical
processor~\cite{Bluvstein_2023,hangleiter2024fault}.
Two features of this setting based on sparse IQP circuits make the XEB fragile, however. Without error
correction, the circuit fidelity it estimates decays at least as the product of
the gate fidelities~\cite{Arute_2019}, so for large circuits on noisy devices
only a small fraction of the ideal value is achieved. Meanwhile, the sparsity
that makes these circuits attractive also gives classical algorithms structure
to exploit.

In this work we show that, for sparse IQP circuits, \emph{the XEB can be
heuristically spoofed}: classical algorithms can generate samples far from the
ideal output distribution that nonetheless achieve high XEB scores. Our
matrix-product-state (MPS)-based spoofer (Sec.~\ref{sec:spoofers}) builds a low-bond-dimension
matrix product state from exact local expectation values of the sparse IQP circuit, which can be computed efficiently on a classical computer, and reaches XEB values orders of magnitude higher than those we
measure on a real quantum computer for random sparse IQP circuits with up to 54 qubits. Combining these hardware measurements with a simple model of how the XEB scales with the two-qubit gate fidelity, we conclude that even with a two-qubit gate fidelity of 0.999, which is the state of the art, a quantum device with square-grid topology cannot outperform this spoofer.

We also present two algorithms that exploit the sparsity of IQP circuits to
compute exact amplitudes, generalizing the basic method in Ref.~\cite{Codsi2023RGraphs} from independent sets to forests and to
graphs of low treewidth (Sec.~\ref{sec:probcomp}). Our method based on tensor network contraction computes amplitudes of sparse anti-concentrated 54-qubit IQP circuits in approximately ten seconds on
GPUs. This method can be combined with the marginal-free sampler of Ref.~\cite{Bravyi2022_without_marginals} to sample from large IQP circuits. Our second method,
based on iterative marginalization, derives the generalization to forests
directly from the amplitude expression and makes its cost explicit. The amplitude calculators also power a second spoofer, which selects
high-probability bitstrings from a random candidate set and reaches even higher
XEB scores than the MPS spoofer, albeit inefficiently. Finally, they give an estimate of the exact ideal XEB of the very circuits we run on hardware,
rather than an extrapolated or Clifford-angle estimate.

The limitations of the XEB have motivated \emph{peaked circuits}, whose outputs
concentrate on a few bitstrings that can be checked efficiently, as candidates
for verifiable quantum advantage~\cite{Aaronson2024, Gharibyan2025}. In
Sec.~\ref{sec:verifiable} we show that for IQP circuits this route is also
classically accessible: whether a circuit is peaked, and where its peaks lie,
can be determined classically efficiently. To do this in practice, we provide algorithms for the estimation of the collision probability, the estimation of Pauli expectation values, and marginal probabilities of IQP circuits.

The rest of the paper is organized as follows. Section~\ref{sec:related}
reviews relevant related work, and Sec.~\ref{sec:background} introduces sparse IQP circuits, their complexity guarantees, classical sampling methods and the XEB. Section~\ref{sec:spoofers} presents both spoofers, compares them with the ideal XEB and with IQM hardware, and estimates the gate fidelities needed to outperform them. Section~\ref{sec:probcomp} introduces our
amplitude calculators and benchmarks the tensor network contraction method. Section~\ref{sec:verifiable} treats the classical characterization of peaked IQP circuits, and
Sec.~\ref{sec:conclusion} summarizes the results and discusses open
questions.

\section{Related Works}
\label{sec:related}

\noindent{\textbf{Spoofing the XEB.}}
The conjectured hardness of spoofing the XEB~\cite{Aaronson2020_spoofing} has
been tested by a series of classical attacks. Barak, Chou and Gao spoof the XEB of shallow circuits by exploiting
their small light cones~\cite{barak2020spoofinglinearcrossentropybenchmarking},
and tensor-network contraction has produced samples matching the XEB reported
for the Sycamore experiment~\cite{Pan2022solving}. Gao and coauthors show that
a substantial XEB can be obtained without simulating the full circuit, by
exploiting how noise and circuit structure shape the score~\cite{Gao2024}. For the hypercube IQP circuits of Ref.~\cite{Bluvstein_2023},
a spoofer in the spirit of Ref.~\cite{Gao2024} was found to lose effectiveness
rapidly as circuit layers are added. These attacks target random circuits and rely partly on geometric locality.
Our spoofers instead exploit the commuting structure and sparse interaction
graphs of IQP circuits, and require no geometric locality.

\noindent{\textbf{Classical Simulation of IQP Circuits.}}
Polynomial algorithms for noisy sampling have been introduced for random circuits in Ref.~\cite{aharonov2023polynomial} and for IQP circuits in Refs.~\cite{bremner2017achieving, rajakumar2024polynomial}, although these asymptotic results do not by themselves establish practical simulation costs at experimental sizes. A fast simulation method tailored to the specific IQP circuit family in Ref.~\cite{Bluvstein_2023} was proposed in Ref.~\cite{maslov2024fast}. This last work targets noiseless IQP circuits, as we do in this paper.

\noindent{\textbf{Computing IQP Amplitudes.}}
Computing exact XEB scores at the circuit sizes relevant to our spoofers
requires fast amplitude computation. Our starting point is that of
Codsi and van de Wetering~\cite{Codsi2023RGraphs}, who remove qubits until
the remaining interaction graph is an independent set, so that the
amplitude becomes a sum over separable circuits
(Sec.~\ref{subsec:sampling_methods}). They also observe that, for very
sparse circuits with $p = 1/n$, removing one node per cycle leaves a forest,
which can be contracted efficiently with tensor network techniques. A tensor network contraction for sampling from IQP circuits was also proposed in Ref.~\cite{park2023complexityphasetransitionsinstantaneous}. Our two
algorithms develop this direction for the sparse regime of
Eq.~\eqref{eq:edge-probability}, whose interaction graphs contain many more
cycles. The tensor network method removes qubits and contracts the
resulting tensor network, with a cost exponential in the number of removed
qubits and in the treewidth of the remaining graph. The qubits to remove
can be chosen heuristically so that the remaining graph has low treewidth
or, if feasible, form a feedback vertex set, whose removal leaves a forest
(treewidth 1). The iterative marginalization method sums explicitly over
the nodes of a forest and enumerates the bits of a feedback vertex set,
chosen as small as possible, with a cost exponential only in its size.
Since an independent set is also a forest, both methods require removing at
most as many qubits as the basic method in Ref.~\cite{Codsi2023RGraphs}.

\noindent{\textbf{Verifiable Advantage.}}
Recently, random peaked circuits, whose outputs concentrate on a few
bitstrings, have been proposed as candidates for verifiable
advantage~\cite{Aaronson2024, Gharibyan2025}. We argue
that for peaked IQP circuits whose peaks have probability at least
$1/\mathrm{poly}(n)$, the peaks can be identified classically in polynomial
time, so such circuits offer at most a polynomial advantage. IQP circuits
have also been proposed as circuits with a hidden verifiable
structure~\cite{ShepherdBremner2009, Bremner2025, Hangleiter2026}, some of
which have been classically solved~\cite{KahanamokuMeyer2019Forging,
Gross_2025}.

\section{Background}
\label{sec:background}

\subsection{IQP Circuits}
\label{subsec:iqp}

IQP circuits were introduced by Shepherd
and Bremner~\cite{ShepherdBremner2009}. They gained widespread attention after Bremner, Jozsa and
Shepherd~\cite{BremnerJozsaShepherd2011} showed that, although these circuits
are not universal, an efficient classical algorithm that samples
from the output distribution of every IQP circuit, up to multiplicative error in the probabilities,
would collapse the polynomial hierarchy to its third level. Sampling is
therefore hard in the worst case. The non-collapse of the hierarchy is a widely believed
conjecture in complexity theory.

An IQP circuit on $n$ qubits has the form
\begin{equation}
  U = H^{\otimes n} D \, H^{\otimes n},
  \label{eq:iqp}
\end{equation}
where $D$ is diagonal in the computational basis. All gates composing $D$
commute and can therefore be applied in any order, or in principle
simultaneously, which motivates the name \emph{instantaneous}. The diagonal block $D$ can contain interactions of any locality. 

In this work, $D$ consists of single-qubit $Z$ rotations $R_Z(b_j) = \mathrm{diag}(1, e^{ib_j})$, which are usually called phase gates and differ from the standard $Z$ rotation by a global phase $e^{ib_j/2}$, and two-qubit controlled-phase gates
$CP(w_{k\ell})=\mathrm{diag}(1,1,1,e^{iw_{k\ell}})$, with continuous angles $b_j$ and $w_{k\ell}$. For $\boldsymbol{z}\in\{0,1\}^n$, it acts as
$D\ket{\boldsymbol{z}}=e^{i\phi(\boldsymbol{z})}\ket{\boldsymbol{z}}$, with phase function
\begin{equation}
  \phi(\boldsymbol{z}) = \sum_{j\in V} b_j z_j
       + \sum_{(k,\ell)\in E} w_{k\ell} z_k z_\ell ,
  \label{eq:phase-function}
\end{equation}
where $G = (V,E)$ is the \emph{interaction graph} of the circuit, with one
vertex (or node, we use the words interchangeably) per qubit and one edge per two-qubit gate, and where the gate angles $b_j$ and $w_{k\ell}$ correspond to the biases of the nodes and the weights of the edges, respectively (Fig.~\ref{fig:summary} (a) and (b)). To see why $\phi$ should have this form, one simply has to look at what phases $ \ket{\boldsymbol{z}}$ gets when each gate is applied; whenever an $R_Z(b_j)$ is applied on qubit $j$, the additional phase is $e^{ib_j z_j}$, and whenever a $CP(w_{k\ell})$ is applied on qubits $k,\ell$, the additional phase is $e^{iw_{k\ell} z_kz_\ell}$.

For a target bitstring $\boldsymbol{x}$, since $\bra{\boldsymbol{x}}H^{\otimes n}\ket{\boldsymbol{z}}=2^{-n/2}(-1)^{\boldsymbol{x}\cdot \boldsymbol{z}}$ and $H^{\otimes n}\ket{\boldsymbol{0}}=2^{-n/2}\sum_z\ket{\boldsymbol{z}}$, the output
amplitudes are
\begin{equation}
  A(\boldsymbol{x}) = \bra{\boldsymbol{x}}U\ket{\boldsymbol{0}}  = \frac{1}{2^n}\sum_{\boldsymbol{z}\in\{0,1\}^n} (-1)^{\boldsymbol{x}\cdot \boldsymbol{z}}\, \exp(i\phi(\boldsymbol{z}))
\label{eq:amplitude}
\end{equation}
and the output probabilities are $p(\boldsymbol{x})=|\bra{\boldsymbol{x}}U\ket{\boldsymbol{0}}|^2$. Since $\phi$ is a sum of one term per vertex and one per edge of $G$, each summand factorizes into local factors. This structure is
what the methods of Sec.~\ref{sec:probcomp} exploit.

Although sampling from IQP circuits is believed to be classically hard in the worst case, as we discuss later in Sec.~\ref{subsec:complexity_guarantees}, some related quantities can be estimated efficiently for any IQP circuit. First, Pauli expectations of IQP circuits can be estimated efficiently to additive precision, as follows from the general simulation framework
of Ref.~\cite{Nest2011}. In Appendix~\ref{app:sec:pauli} we present an algorithm for this. Second, IQP circuits admit a \emph{poly-box}~\cite{Pashayan2020fromestimationof}, that is, a classical algorithm that estimates any marginal (including bitstring probabilities) efficiently to additive precision. In Appendix~\ref{app:sec:marginal_probability} we give an algorithm for this purpose. Finally, the collision probability of the output distribution, i.e.\ its squared 2-norm, can also be estimated efficiently to additive
precision, for which we provide an algorithm in Appendix~\ref{app:sec:algorithm_to_estimate_collision_probability}.

\subsection{Sparse IQP Circuits} \label{subsec:sparse}

The circuits we consider are a variant of the sparse IQP circuits of
Bremner, Montanaro, and Shepherd~\cite{bremner2017achieving}. In their
construction, each pair of
qubits is connected by a non-trivial two-qubit gate independently with
probability
\begin{equation}
    p = \gamma \log(n)/n,
\label{eq:edge-probability}
\end{equation}
where here and in the rest of the paper $\log$ denotes the natural logarithm. The interaction graph $G$ is therefore an Erd\H{o}s--R\'enyi random graph
$G(n,p)$. $\gamma$ controls the sparsity of the graph, with the average degree scaling as $\sim\gamma\log(n)$ (for small graph instances $p$ can exceed one, and we obtain a complete graph).
This choice of circuits balances two
requirements. On the one hand, the $O(n\log n)$ two-qubit gates are sparse
enough for the circuit to be compiled onto a square-grid architecture in
depth $O(\sqrt{n}\log n)$. On the other hand, they are dense enough for the
output distribution to anti-concentrate when $\gamma$ is sufficiently large. Anti-concentration is a key
ingredient of the hardness arguments, since it allows additive
estimates of output probabilities to yield multiplicative estimates
for a non-negligible fraction of instances
(Sec.~\ref{subsec:complexity_guarantees}).

IQP circuit ensembles were first introduced with discrete angles, and motivated partly by their use as quantum generative models, subsequent works
replaced the discrete angles with continuous ones drawn uniformly at
random~\cite{park2023complexityphasetransitionsinstantaneous, Shen_2026}. This
changes the corresponding average-case hardness assumption, but not the
structural properties of the ensemble. We adopt this continuous-angle ensemble throughout:
$G$ is drawn from $G(n,p)$ with $p$ as in Eq.~\eqref{eq:edge-probability},
and the biases $b_j$ and weights $w_{k\ell}$ in Eq.~\eqref{eq:phase-function}
are drawn independently and uniformly from $[0,2\pi)$. Anti-concentration results for sparse IQP circuits with continuous random angles have been established for $\gamma > 2$ in Ref.~\cite{Shen_2026} (called $c$ there), which is supported by the prior numerics in Ref.~\cite{park2023complexityphasetransitionsinstantaneous}. We set up our circuit ensembles with $\gamma = 1,3$ in Sec.~\ref{sec:spoofers} to explore different graph densities (our results for $\gamma =5$ are in Appendix~\ref{app:xeb}).

For sparse IQP circuits, local Pauli expectations and local marginals can
be computed exactly. A local quantity only involves the gates acting on the
few qubits it depends on, since all other gates of $D$ cancel. With the edge
probability of Eq.~\eqref{eq:edge-probability}, each qubit has on average
about $\gamma \log n$ neighbors, so the cost of a quantity on a constant
number of qubits grows only logarithmically with $n$. Our MPS spoofer
(Sec.~\ref{sec:spoofers}) is built from these exact local quantities.

\subsection{Complexity Guarantees}
\label{subsec:complexity_guarantees}

The key ingredient when discussing IQP hardness of sampling is
anti-concentration: an ensemble of circuits is anti-concentrated if there
exist constants $\alpha, \beta > 0$ such that, for every
$\boldsymbol{x} \in \{0,1\}^n$, a random circuit $U$ from the ensemble
satisfies $\Pr_U\big(|\langle \boldsymbol{x}|U|\boldsymbol{0}\rangle|^2 \geq
\alpha / 2^{n}\big) \geq \beta$~\cite{park2023complexityphasetransitionsinstantaneous}, i.e.\ a constant
fraction of the output probabilities are not much smaller than uniform. For IQP circuits, this holds whenever the second moment of the output
probabilities is at most a constant divided by
$2^{2n}$~\cite{Hangleiter2018anticoncentration}, and for sparse IQP circuits
when $\gamma$ is large enough~\cite{bremner2017achieving}. This 
holds as well for continuous angles~\cite{park2023complexityphasetransitionsinstantaneous, Shen_2026}.

As we mentioned in Sec.~\ref{subsec:iqp}, efficient classical sampling from the output distributions up to multiplicative error in the probabilities would collapse the polynomial hierarchy. In a follow-up work, Bremner, Montanaro, and Shepherd therefore considered approximate sampling in total variation distance~\cite{bremner2017achieving} from sparse IQP circuits. They showed that, under plausible average-case hardness conjectures, efficient classical sampling with constant additive error would also imply a collapse of the polynomial hierarchy. Their argument uses anti-concentration, which they prove for the IQP circuit families in their analysis.

\subsection{Sampling Methods} 
\label{subsec:sampling_methods}

To turn probabilities into samples, we use the gate-by-gate method of
Bravyi, Gosset and Liu~\cite{Bravyi2022_without_marginals}, which avoids
computing marginals. In this method, the gates of the circuit are applied one at a time,
while a single bitstring is kept that is always an exact sample from the
output distribution of the circuit applied so far. After each gate, this
bitstring is updated using the output probabilities of the few candidate
bitstrings that differ from it only on the qubits the gate acts on. Exact
sampling thus requires a number of probability evaluations that grows only
linearly with the number of gates. For IQP circuits the procedure simplifies
further. Diagonal gates leave the computational-basis distribution
unchanged, so only the final Hadamard gates trigger updates, thus requiring only $2n$ amplitude computations. The partial
circuits are IQP circuits in which some final Hadamards are missing, and
their amplitudes take the form of Eq.~\eqref{eq:amplitude} up to known prefactors.

An efficient algorithm for exactly computing IQP output probabilities would
therefore yield an efficient exact sampler, contradicting the complexity
guarantees above. The aim of the methods in Sec.~\ref{sec:probcomp} is thus
not a polynomial-time algorithm, but an exponential cost that is far smaller
for sparse IQP circuits than for generic circuits of the same size. Our starting point is the work of Codsi and van de
Wetering~\cite{Codsi2023RGraphs}. Their key observation is that, if the
interaction graph has an independent set of $k$ nodes, the other $n-k$
qubits can be removed, and the amplitude can be rewritten, using the
ZX-calculus, as a sum over the $2^{n-k}$ bitstrings of the removed qubits,
where each summand corresponds to a separable $k$-qubit circuit. Since each
of these circuits can be evaluated with $O(k)$ operations instead of
$O(2^k)$, this yields a saving over a naive evaluation of the sum. They
suggest taking a maximum independent set, although finding one is NP-hard.
We refer to this as the basic method in Ref.~\cite{Codsi2023RGraphs}, which also discusses possible refinements, such as
contracting trees with tensor network techniques for very sparse circuits.

\subsection{XEB, Advantage and Spoofing}
\label{subsec:xeb}

The XEB~\cite{Boixo_2018,Arute_2019} scores an
arbitrary distribution $q$ against the ideal distribution $p$,
\begin{equation}
  \XEB(p,q) := 2^n\sum_{\boldsymbol{x}} q(\boldsymbol{x})\,p(\boldsymbol{x}) - 1 .
  \label{eq:xeb-def}
\end{equation}
Since it is an expectation over $\boldsymbol{x}\sim q$, it can be estimated to additive
precision by sampling from $q$, and one can argue that the sample complexity is independent of $n$ when all $p(x)$ scale roughly as $\mathcal{O}(2^{-n})$. Hence, XEB is an easier score to compute, compared to total variation distance. The price is that a high XEB does not imply closeness to $p$: the score is
maximized by concentrating on the most probable bitstrings rather than by
$q = p$. A
uniform sampler scores $0$, and an ideal sampler scores
$\XEB(p,p)=2^n\sum_x p(x)^2-1$, close to one for Haar-random circuits. Under
reasonable noise assumptions, the XEB estimates
the fidelity, as argued for real hardware in Ref.~\cite{Arute_2019}. For the sparse
IQP ensembles considered here, however, this need not hold,
especially for small $\gamma$, so we deploy the XEB as it is used in quantum advantage
experiments: as a common score for comparing hardware, spoofers and ideal
sampling, rather than as a fidelity estimate.

In such an experiment, a device samples from circuits too large to simulate,
and advantage is claimed if its XEB exceeds what any classical algorithm can
achieve with comparable resources~\cite{Arute_2019}. This test has two
limitations. First, it is costly to verify: each ideal probability requires a
classical simulation, so the score can only be computed where the circuit is
still tractable or extrapolated from such cases.
Second, the XEB is not a faithful similarity metric: concentrating all samples on the
most likely bitstring scores $2^n\max_x p(x)-1\ge\XEB(p,p)$, so a classical
challenger need not sample from $p$, but only produce heavy outputs. This
opens the door to spoofing (Sec.~\ref{sec:related}), which we show empirically in
Sec.~\ref{sec:spoofers} to be effective for sparse IQP circuits.

\subsection{Verifiable Quantum Advantage using Peaked Circuits} \label{subsec:verifiable_quantum_supremacy}
    As mentioned earlier, for a long time, the gold standard of quantum advantage experiments has been linear cross-entropy benchmarking. But within this experiment, for a referee to verify that the samples were indeed produced from the true distribution, they would have to compute the XEB of these samples. Although the number of samples required for estimation can be shown to be efficient when every probability is $\frac{\alpha}{2^n}$ for some constant $\alpha$, computing the XEB still requires computing the true amplitudes. This is inefficient in general, making XEB-based experiments possibly hard to exactly replicate for classical algorithms, but somewhat equally hard for the referee to verify correctness.

    Hence, there has been significant interest recently in efficiently verifiable advantage experiments. One of the more popular examples concerns \textit{peaked circuits}, where the aim is to construct quantum circuits that have output distributions with only a few bitstrings having large probabilities~\cite{Aaronson2024, Gharibyan2025, Udalov2025}. In Ref.~\cite{Aaronson2024}, the authors discuss in more detail the kind of verifiable advantage problems that one can design given the capability to construct peaked circuits reliably --- either to identify if a given circuit is a peaked circuit, or to find the peaked bitstrings. A quantum computer can easily solve both problems simply by sampling from the circuit and analyzing the results, and the hope is that it is difficult for any classical algorithm.

\section{Spoofing XEB-based Advantage Experiments of Sparse IQP Circuits}
\label{sec:spoofers}
In this section, we explain two methods for heuristically spoofing XEB-based advantage experiments involving sparse IQP circuits: a classically efficient MPS-based approach that empirically outperforms current square-grid superconducting quantum hardware by more than 1-2 orders of magnitude, and an inefficient spoofer that we run for up to 40 qubits for anti-concentrated circuits, but the timing analysis of Sec.~\ref{subsec:benchmarking} suggests this value can be pushed tens of qubits higher.

The existence of the efficient MPS-based spoofer implies that XEB-based sparse IQP experiments on square-grid topology, for which the circuits were originally proposed~\cite{bremner2017achieving}, will require very high two-qubit-gate fidelities ($>0.999$) to claim advantage. As the inefficient spoofer provides XEB scores which outperform even an ideal circuit sampler, any fault-tolerant advantage experiment has to use enough logical qubits to ensure that even a small constant number of amplitude calculations is intractable, which we speculate, based on our results, is somewhere above 100 qubits.

\subsection{MPS-based Spoofer} \label{subsec:mps_spoofer}

    Here, we discuss the details of our MPS-based spoofer. Our construction is inspired by the algorithm introduced in Ref.~\cite{Cramer2010} that can be used to build MPS~\cite{Jozsa2006,Perezgarcia2007} approximations of quantum states using descriptions of local reduced density matrices. 
    
    We start by choosing an appropriate bond dimension $B$ of the MPS approximation we are aiming to construct, as well as a linear ordering of the qubits. Define $\rho^{(i)}$ to be the reduced state of $\lceil \log_2 B \rceil + 1$ qubits starting from the $i^{\text{th}}$ qubit (according to the chosen qubit ordering). That is, the reduced state of qubits $i, i+1, \dots, i + \lceil \log_2 B \rceil$. The next step of the protocol is to compute all the $\rho^{(i)}$s. This is efficient since, as mentioned in Sec.~\ref{subsec:sparse}, local expectations of sparse IQP circuits can be computed exactly and efficiently. Our spoofer is the principal eigenstate of $\rho ^ {(1)} \otimes \mathds1^{\otimes n-\lceil \log_2 B \rceil - 1} + \mathds1 \otimes \rho ^ {(2)} \otimes \mathds1^{\otimes n-\lceil \log_2 B \rceil - 2} + \dots + \mathds1^{\otimes n-\lceil \log_2 B \rceil-1} \otimes \rho ^ {(n-\lceil \log_2 B \rceil)}$. We use DMRG~\cite{Schollwock2011} to obtain an MPS approximation to this principal eigenstate with bond dimension $B$, from which samples can be generated efficiently.
    
    Although there is no guarantee that the resulting MPS is a good approximation of the target state, we empirically show that the XEB produced by this state is very high. We see this phenomenon as an artifact of the XEB being an imperfect score for evaluating the quality of samples. For general random circuits, where efficient classical computation of local reduced density matrices is not possible, such an MPS approximation cannot be used.

    \begin{figure*}[t]
    \centering
    \includegraphics[width=\textwidth]{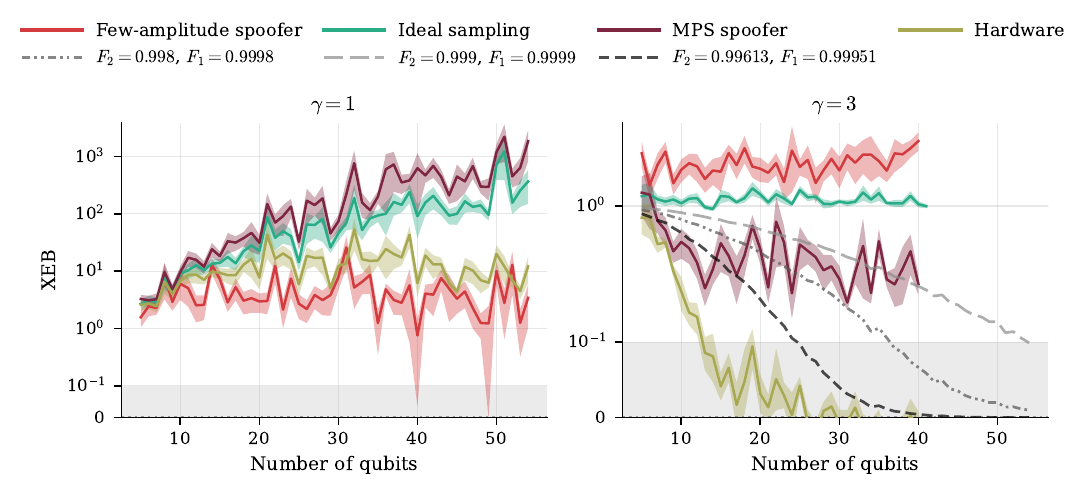}
    \caption{%
    The linear cross-entropy benchmark (XEB) performance of the heuristic spoofers against real hardware and an ideal sampler, for sparse random IQP circuits with $\gamma = 1$ (left) and $\gamma = 3$ (right). The mean is taken over 10 circuits for each $(\gamma,n)$, with the shaded region showing one standard error. We see the efficient MPS spoofer significantly outperforming samples from IQM \texttt{Emerald}, while for the anti-concentrated regime ($\gamma = 3$) the few-amplitude spoofer is consistently larger than the ideal XEB value. Due to the fluctuation in small values, we switch to a linear plot below $10^{-1}$ (the gray band). For $\gamma=3$, we also equate the XEB with an idealized fidelity of the form $F_1^{\#1q}F_2^{\#2q}$, the product of single- and two-qubit gate fidelities for square-grid transpilations (dashed lines). Even pushing these to the limits of physical error rates appears insufficient to beat the spoofer. 
    }
    \label{fig:xeb}
\end{figure*}

\subsection{Spoofing Using Very Few Amplitudes} \label{subsec:few_amplitudes}
    
    Now, we move on to an inefficient spoofer that can produce extremely high XEB scores, with only very few amplitude computations required. For high values of $\gamma$, we expect roughly a constant proportion of the output probabilities of these IQP circuits to exceed $1/2^n$. We exploit this by sampling a few bitstrings uniformly at random from $\{0,1\}^n$, computing their probabilities, and as soon as we find a bitstring with probability greater than $1/2^n$, we report our samples to be evaluated as just this single bitstring. For a bitstring with probability $\beta/2^n$, $\beta > 1$, we have $\XEB(p,q) = \beta - 1$. 
    
    This spoofing technique is applicable for general random circuits, but is more significant in the case of sparse IQP circuits, as the algorithms in Sec.~\ref{sec:probcomp} make amplitude computations much cheaper. As a consequence of this, this line of spoofing is particularly interesting for sparse IQP circuits as it gives a threshold of the number of fault-tolerant qubits required for a demonstration of genuine quantum advantage.

\subsection{XEB Scores}
\label{subsec:xeb-scores}
In Fig.~\ref{fig:xeb} we compare the performance of our classical spoofing samplers to the XEB of a current quantum device, IQM \texttt{Emerald}, and that of a noiseless (ideal) quantum computer, averaging over 10 circuits for each number of qubits. We used Quimb~\cite{gray2018quimb} for the DMRG computations required for finding the leading eigenstates. We compare two regimes: $\gamma=1$, the non-anti-concentrated regime where entanglement is not sufficient to prevent the cross-entropy from growing superpolynomially, and $\gamma=3$, where the distributions anti-concentrate~\cite{Shen_2026} (and we expect sampling to be classically difficult). Results for $\gamma=5$ can also be found in Appendix~\ref{app:xeb}.

The MPS spoofer, implemented here with bond dimension $B=4$ and with the locality of the reduced density matrices being 2 (instead of $\lceil \log_2 4 \rceil + 1 = 3$), is able to outperform the hardware by a significant margin. It appears to also scale better than an idealistic hardware model, $\mathrm{XEB}_\text{expected} = F_1^{\#1q}F_2^{\#2q}$, where we assume the XEB is represented by the product of all one- and two-qubit gate fidelities ($F_1$ and $F_2$, respectively). Analysis with various fits on this data can be found in Appendix~\ref{app:xeb}. Given the gap between this idealized and real hardware performance (illustrated by the black dashed line, which reflects the median gate statistics during circuit execution), and the scope to further optimize over hyperparameter $B$, we conclude that beating this spoofer requires pushing into the early fault-tolerant error regimes, at least for square-grid-based architectures. 

For our few-amplitude spoofer, we used the highest amplitude among $10$ uniformly chosen bitstrings. We can see that the XEB scores of the spoofer stay constant for all considered values of $\gamma$, and when the circuit enters the anti-concentration regime $(\gamma=3)$, this spoofer consistently achieves XEB scores higher than even the ideal distribution. As a consequence, anti-concentration-based XEB-supremacy experiments should compare quantum wall times required for generating samples with this spoofer, rather than the wall time required to generate samples from circuits classically. As mentioned in Sec.~\ref{subsec:sampling_methods}, generating  IQP samples requires $2n$ amplitude computations, while this spoofer requires far fewer. This reduction is a massive boost for competing classical algorithms. Hence, although this spoofer requires computing amplitudes and is thus classically inefficient, its impact on the discussion regarding supremacy is nevertheless important. 

Since we use exact amplitudes to calculate the XEB scores in  Fig.~\ref{fig:xeb}, we have kept the number of shots relatively limited (200 for the ideal samples, 400 for the MPS spoofer and the hardware). This means that on a logarithmic scale,  shot noise has a disproportionate effect for small values, motivating our use of a linear scale below a given threshold. For $\gamma=5$, where the values of the MPS and the hardware fall faster, more shots are required to make the results unambiguous; our results are in Appendix~\ref{app:xeb}. This ambiguity provides some slim hope for a hardware advantage.

\section{IQP Amplitude Computation}
\label{sec:probcomp}

In this section, we introduce algorithms that can be used to compute amplitudes of IQP circuits, whose efficiency improves with the sparsity of the circuits. This enables the exact sampling algorithm described in Sec.~\ref{subsec:sampling_methods} and the calculation of the XEB scores described in the previous section. We present two ideas, both of which extend the core concept of Ref.~\cite{Codsi2023RGraphs}.

We start by splitting the expression of an IQP amplitude into two terms simply by replacing any single qubit $\ket{+}$ state in the amplitude expression with $\ket{0}$ and $\ket{1}$. This is the choice of a qubit that we will remove. We combine this with a result from Ref.~\cite{rajakumar2024polynomial}, which shows that $CP(\theta) \ket{j} \ket{\psi} = \ket{j} R_Z(j\theta) \ket{\psi}$ for any angle $\theta$, single qubit state $\ket{\psi}$ and $j \in \{0,1\}$, to replace controlled-phase gates with single-qubit $R_Z$ gates, in these two summand terms (see Lemma~\ref{le:rajakumar}).

In each of the two summands, we thus replace every controlled-phase gate acting on the removed qubit with a single-qubit $Z$ rotation. The original $n$-qubit amplitude thus becomes a linear combination of two $(n-1)$-qubit amplitudes, with the chosen qubit removed. Repeating this procedure for any number of $n-\ell$ qubits, we can write the original amplitude as a linear combination of $2^{n - \ell}$ amplitudes, each corresponding to an $\ell$-qubit circuit. Combining this qubit-removal method with ideas from the tensor network literature yields the first of our improved algorithms for computing IQP amplitudes, described below. More details about this way of qubit removal can be found in Appendix~\ref{app:sec:qubit_removal_without_ZX_calculus}. The method in Ref.~\cite{Codsi2023RGraphs} also begins with such qubit removals, but it is done using ZX calculus.

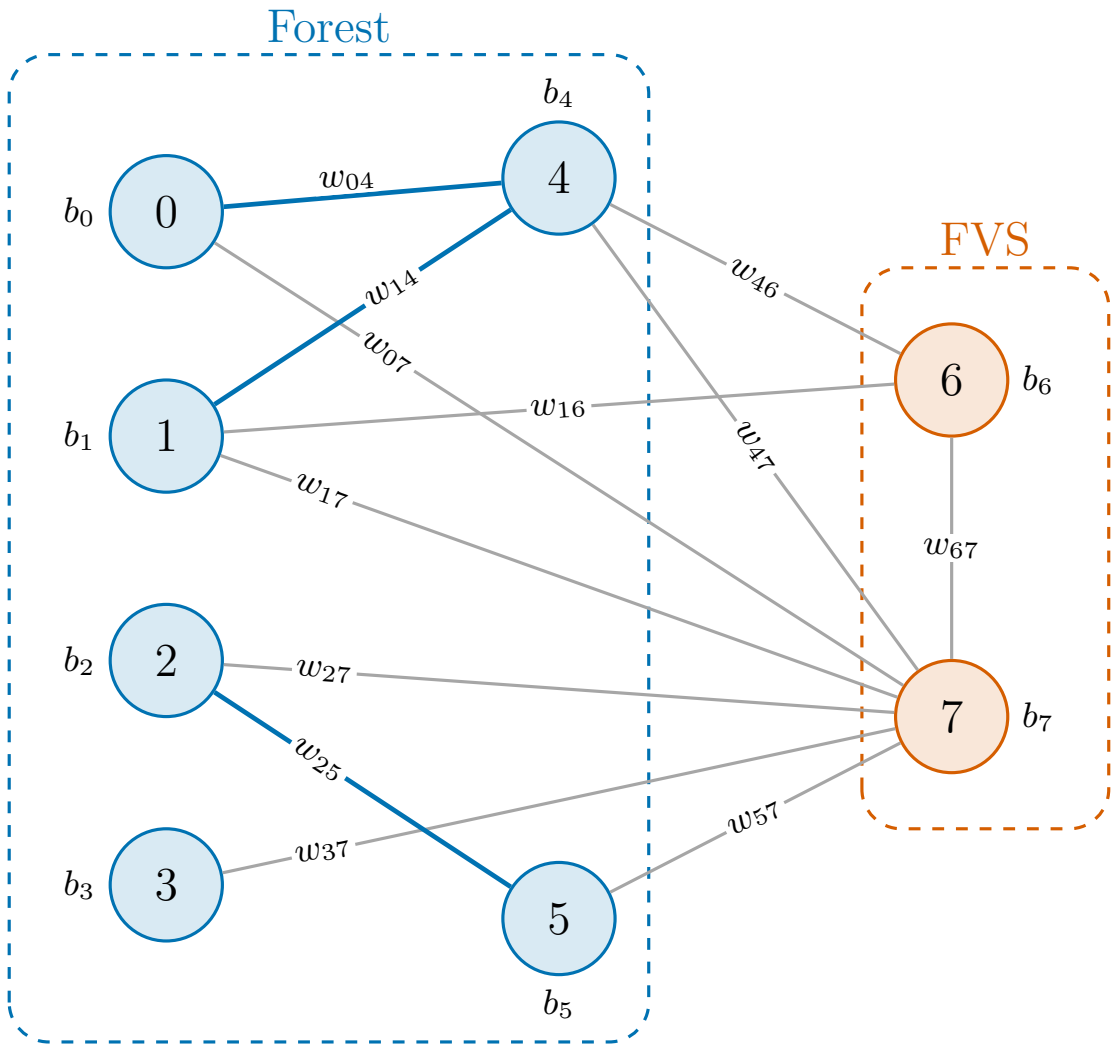
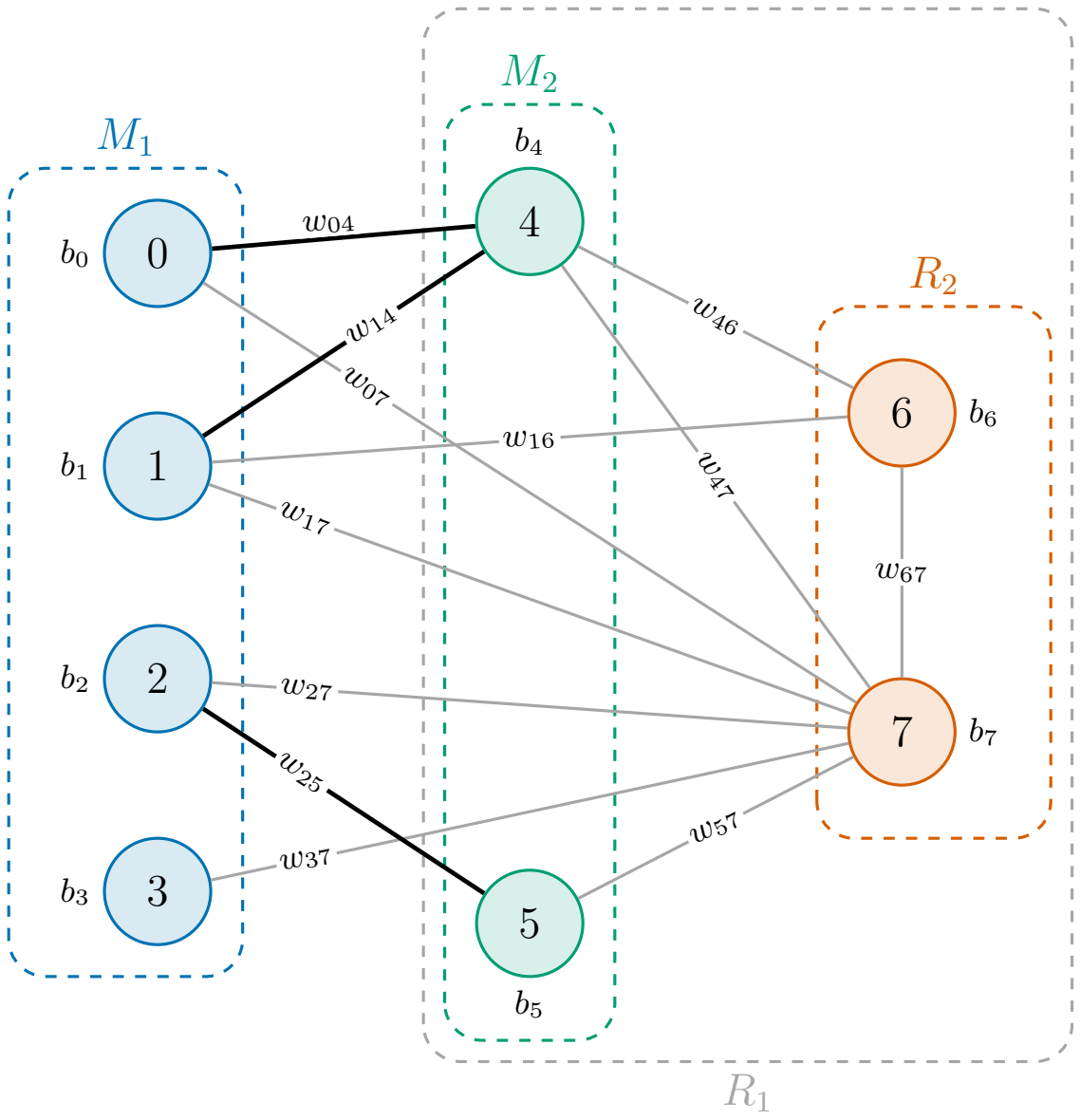
\begin{figure*}[t]
\centering
\subfloat[Forest and feedback vertex set.\label{fig:graph2_forest}]{%
\resizebox{0.44\textwidth}{!}{%
\begin{tikzpicture}[
    fnode/.style={neuron, draw=cMone, fill=cMone!15},
    fvsnode/.style={neuron, draw=cMtwo, fill=cMtwo!15},
    fedge/.style={edge, draw=cMone, line width=1.2pt},   %
]

\path (2.5, -4.6) rectangle (8.6, 5.3);
\node[font=\large, below] at (5.55, -4.6) {\phantom{$R_1$}};

\draw[group, draw=cMone] (-1.4, -4.4) rectangle (4.3, 4.4);
\node[font=\large, above, text=cMone] at (1.45, 4.4) {Forest};

\draw[group, draw=cMtwo] (6.2, -2.5) rectangle (8.4, 2.5);
\node[font=\large, above, text=cMtwo] at (7.3, 2.5) {FVS};

\node[fnode, label={left:$b_0$}] (n0) at (0,  3) {$0$};
\node[fnode, label={left:$b_1$}] (n1) at (0,  1) {$1$};
\node[fnode, label={left:$b_2$}] (n2) at (0, -1) {$2$};
\node[fnode, label={left:$b_3$}] (n3) at (0, -3) {$3$};

\node[fnode, label={above:$b_4$}] (n4) at (3.5,  3.3) {$4$};
\node[fnode, label={below:$b_5$}] (n5) at (3.5, -3.3) {$5$};

\node[fvsnode, label={right:$b_6$}] (n6) at (7,  1.5) {$6$};
\node[fvsnode, label={right:$b_7$}] (n7) at (7, -1.5) {$7$};

\draw[redge] (n0) -- node[wlabel, pos=0.25, sloped] {$w_{07}$} (n7);
\foreach \i in {1,2,3} {
    \draw[redge] (n\i) -- node[wlabel, pos=0.15, sloped] {$w_{\i 7}$} (n7);
}
\draw[redge] (n1) -- node[wlabel, pos=0.5, sloped] {$w_{16}$} (n6);
\foreach \i in {4,5} {
    \draw[redge] (n\i) -- node[wlabel, pos=0.5, sloped] {$w_{\i 7}$} (n7);
}
\draw[redge] (n4) -- node[wlabel, pos=0.5, sloped] {$w_{46}$} (n6);
\draw[redge] (n6) -- node[wlabel] {$w_{67}$} (n7);

\draw[fedge] (n0) -- node[wlabel, pos=0.45, sloped, above] {$w_{04}$} (n4);
\draw[fedge] (n1) -- node[wlabel, pos=0.6, sloped]        {$w_{14}$} (n4);
\draw[fedge] (n2) -- node[wlabel, pos=0.35, sloped]        {$w_{25}$} (n5);

\end{tikzpicture}%
}}%
\hspace{3em}%
\subfloat[Independent sets $M_1$ and $M_2$.\label{fig:graph2_sets}]{%
\resizebox{0.44\textwidth}{!}{%
\begin{tikzpicture}[
    m1node/.append style={draw=cMone, fill=cMone!15},
    m2node/.append style={draw=cMthree, fill=cMthree!15},
    rnode/.append style={draw=cMtwo, fill=cMtwo!15},
    medge/.style={edge, line width=1.2pt},          %
]

\draw[group, draw=black!35] (2.5, -4.6) rectangle (8.6, 5.3);
\node[font=\large, below, text=black!35] at (5.55, -4.6) {$R_1$};

\draw[group, draw=cMone] (-1.4, -3.8) rectangle (0.8, 3.8);
\node[font=\large, above, text=cMone] at (-0.3, 3.8) {$M_1$};

\draw[group, draw=cMthree] (2.7, -4.4) rectangle (4.3, 4.4);
\node[font=\large, above, text=cMthree] at (3.5, 4.4) {$M_2$};

\draw[group, draw=cMtwo] (6.2, -2.5) rectangle (8.4, 2.5);
\node[font=\large, above, text=cMtwo] at (7.3, 2.5) {$R_2$};

\node[m1node, label={left:$b_0$}] (n0) at (0,  3) {$0$};
\node[m1node, label={left:$b_1$}] (n1) at (0,  1) {$1$};
\node[m1node, label={left:$b_2$}] (n2) at (0, -1) {$2$};
\node[m1node, label={left:$b_3$}] (n3) at (0, -3) {$3$};

\node[m2node, label={above:$b_4$}] (n4) at (3.5,  3.3) {$4$};
\node[m2node, label={below:$b_5$}] (n5) at (3.5, -3.3) {$5$};

\node[rnode, label={right:$b_6$}] (n6) at (7,  1.5) {$6$};
\node[rnode, label={right:$b_7$}] (n7) at (7, -1.5) {$7$};

\draw[redge] (n0) -- node[wlabel, pos=0.25, sloped] {$w_{07}$} (n7);
\foreach \i in {1,2,3} {
    \draw[redge] (n\i) -- node[wlabel, pos=0.15, sloped] {$w_{\i 7}$} (n7);
}
\draw[redge] (n1) -- node[wlabel, pos=0.5, sloped] {$w_{16}$} (n6);
\foreach \i in {4,5} {
    \draw[redge] (n\i) -- node[wlabel, pos=0.5, sloped] {$w_{\i 7}$} (n7);
}
\draw[redge] (n4) -- node[wlabel, pos=0.5, sloped] {$w_{46}$} (n6);
\draw[redge] (n6) -- node[wlabel] {$w_{67}$} (n7);

\draw[medge] (n0) -- node[wlabel, pos=0.45, sloped, above] {$w_{04}$} (n4);
\draw[medge] (n1) -- node[wlabel, pos=0.6, sloped]        {$w_{14}$} (n4);
\draw[medge] (n2) -- node[wlabel, pos=0.35, sloped]        {$w_{25}$} (n5);

\end{tikzpicture}%
}}
\caption{Graph $G = (V, E)$ with node biases and edge weights.
(a) Removing the feedback vertex set $\{6, 7\}$ (orange) leaves a forest
(blue); thick blue edges belong to the forest, and gray edges involve the feedback vertex set.
In this instance $G$ has
 treewidth 3, and our FVS is of  minimum size. The runtime of the amplitude calculation is exponential in the size of the FVS. 
(b) The independent sets $M_1$ and $M_2$
in blue and green, the remaining set $R_2 = V \setminus (M_1 \cup M_2)$
in orange, and the box in gray marking $R_1 = V \setminus M_1 = M_2 \cup
R_2$. Thick edges connect nodes of $M_1$ and $M_2$; these are the edges
subject to the compatibility condition. The marginalized nodes
$M_1 \cup M_2$ are exactly the forest of (a), and $R_2$ is its feedback
vertex set. Exploiting only the structure of the independent set would result in a runtime exponential in the larger set $R_1$.}
\label{fig:graph2_main}
\end{figure*}

\subsection{Tensor Network Method}
\label{subsec:tensor}
    
    Here we present our method of computing IQP amplitudes using tensor networks, which can reduce the computational cost relative to the basic method in Ref.~\cite{Codsi2023RGraphs} (see Sec.~\ref{subsec:sampling_methods} for more details of this method).
     
    Rather than trying to find the qubits to remove that ultimately result in a fully separable circuit, we look for qubits to remove such that the resulting graph is a forest; that is, we look for a feedback vertex set of the graph (as in Fig.~\ref{fig:graph2_main} (a)). The reasoning is that tensor network methods can contract a forest using cost scaling linearly in the number of vertices. This observation is also used in Ref.~\cite{Codsi2023RGraphs} to show that
most circuits with $p = 1/n$, whose interaction graphs have few cycles, can
be simulated in polynomial time. Once we break our amplitude down into a sum of forests by removing $n-\ell$ vertices, we can compute the final amplitude in cost $O(2^{n-\ell} \cdot \ell)$. Since any independent set is also a forest, the number of qubits to remove in our framework will be at most the number of qubits to remove to get fully independent sets. As the computational cost depends primarily on the number of qubits removed, this reduction translates to improved algorithmic scaling.
    
    Similar to maximum independent set computation, finding the minimum number of qubits to remove to make the resulting interaction graph a forest (known as the minimum feedback vertex set problem) is an NP-hard problem~\cite{Karp1972}. However, there are good heuristic algorithms for this~\cite{Zdeborov2016}. In practice, we only remove qubits such that the resulting interaction graph is \emph{close} to a forest; that is, the resulting graph should have a low treewidth. The amplitude calculation of the remaining circuit has cost scaling exponentially in the treewidth also~\cite{Markov2008}. Given these factors, we try to heuristically find an optimal way of removing a few qubits such that the overall tensor network contraction fits on the classical hardware at our disposal.

\subsection{Iterative Marginalization Method}
\label{subsec:formula}

Our second algorithm takes a different route from the tensor network method
of Sec.~\ref{subsec:tensor}. Instead of combining qubit removal with tensor
network contraction, we rewrite the amplitude expression,
Eq.~\eqref{eq:amplitude}, by rearranging its terms and summing explicitly
over the bits of selected qubits, which we refer to as
\emph{marginalizing} over them. Doing this iteratively allows us to go
beyond the single independent set of Ref.~\cite{Codsi2023RGraphs}, by
marginalizing over a family of \emph{compatible} independent sets, as
described in detail in Appendix~\ref{app:formula}.

An example is shown in Fig.~\ref{fig:graph2_main} (b). The set $M_1$ is a
maximum independent set of the graph, as used in
Ref.~\cite{Codsi2023RGraphs}. Since no two nodes of $M_1$ are adjacent,
the phase terms involving a node of $M_1$ contain no other bit of $M_1$, so
their bits can be summed over independently. Each node of $M_1$ then
contributes a closed-form factor, and the rewritten amplitude expression is
a sum only over the bits of the remaining set $R_1 = V \setminus M_1$. Next,
a second independent set $M_2 \subseteq R_1$ can be marginalized if it is
\emph{compatible} with $M_1$, i.e.\ if each node of $M_1$ is adjacent to at
most one node of $M_2$. Summing over the bit of a node of $M_2$ then nests
the factors of its neighbors in $M_1$ inside a new factor, and the
rewritten amplitude expression depends only on the bits of
$R_2 = V \setminus (M_1 \cup M_2)$.

\begin{figure*}[htbp]
\centering
\includegraphics[width=\textwidth]{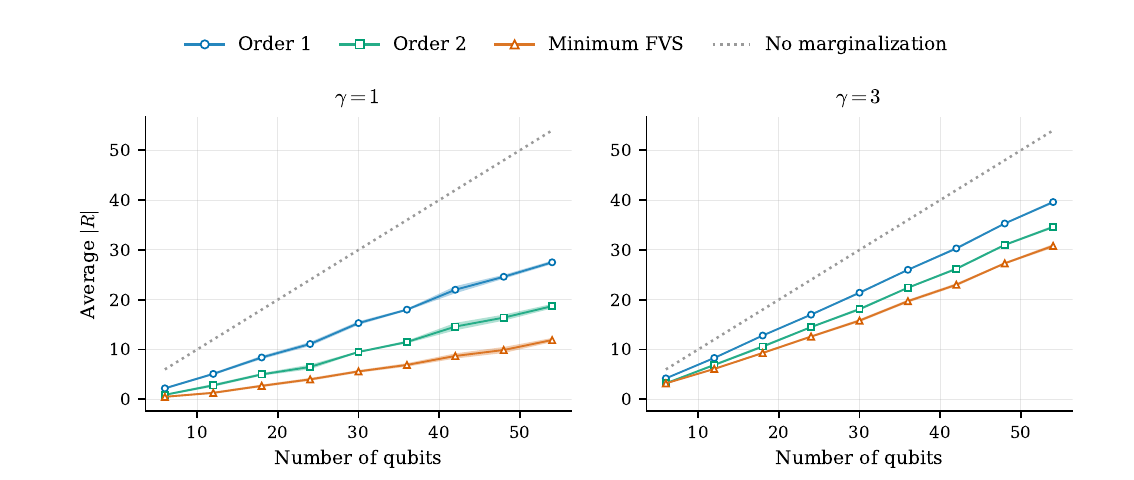}
\caption{Average size of the remaining set of nodes $R$ in the graph, which
determines the cost $(\approx 2^{\vert R\vert})$ of the amplitude computation with the iterative
marginalization method of Sec.~\ref{subsec:formula}, for IQP graph ensembles
with $\gamma = 1$ (left) and $\gamma = 3$ (right), and $|V| = 6, 12, \dots, 54$
qubits (one node per qubit). Three constructions are compared: \emph{order 1}, with $M_1$ a maximum
independent set, which corresponds to the basic method in
Ref.~\cite{Codsi2023RGraphs}; \emph{order 2}, with the same $M_1$ and a
maximum compatible set $M_2$; and the sets obtained from a minimum feedback
vertex set. All sets are computed with the CP-SAT solver of
OR-Tools~\cite{cpsatlp}, which proved every one of them optimal. The dotted
line corresponds to no marginalization, $R = V$. Each point is averaged
over $10$ graphs; shaded regions show one standard error of the mean, but are barely visible.}
\label{fig:R_main}
\end{figure*}

The procedure extends to arbitrary order, with sets $M_1, \dots, M_m$ that
are independent and in which every node is adjacent to at most one node of
the later sets. The marginalized nodes then form a forest, and, conversely,
the nodes of any forest can be arranged into such sets (compare Fig.~\ref{fig:graph2_main} (a) and (b)). The final remaining
set $R$ is therefore a feedback vertex set of the graph, and the best sets
are obtained from a minimum feedback vertex set. Evaluating the nested
factors from the first set to the last requires a single exponential
evaluation per marginalized node and bitstring, so the cost is
$2^{|R|}(1 + |V| - |R|)$ exponential evaluations, where $|V| = n$ and $|R|$
plays the role of the $n - \ell$ removed qubits mentioned above,
compared with $2^{|V|}$ for Eq.~\eqref{eq:amplitude}. Every additional marginalized node halves the
number of summands while adding only one exponential to each of them, so
the cost decreases with every marginalized node beyond the first. Figure~\ref{fig:R_main} compares the average size of $R$ for the constructions of order 1 and 2 and from a minimum feedback vertex set, illustrating how the computational cost falls. In Appendix~\ref{app:formula} we extend the comparison to the sequential
construction of arbitrary order and to heuristic constructions that avoid finding exact maximum independent sets or minimum
feedback vertex sets.

The tensor network method of Sec.~\ref{subsec:tensor} can provide speedups
by potentially working with a smaller set of nodes whose removal leaves a graph of low
treewidth rather than a forest, whereas the iterative marginalization method
requires the marginalized nodes to form a forest. However, the iterative
method provides a more direct generalization of the basic method in
Ref.~\cite{Codsi2023RGraphs}, and its structure allows for an explicit cost
analysis in terms of exponential evaluations, making the improvement
transparent. In hindsight, we note that the structure of the methods resembles known graph techniques such as cutset conditioning and variable elimination (see, e.g.,
Ref.~\cite{KollerFriedman2009}).

\subsection{Benchmarking Tensor Network Computation of IQP Amplitudes}
\label{subsec:benchmarking}

\begin{figure*}[tbh] 
    \centering
    \includegraphics[width=\textwidth]{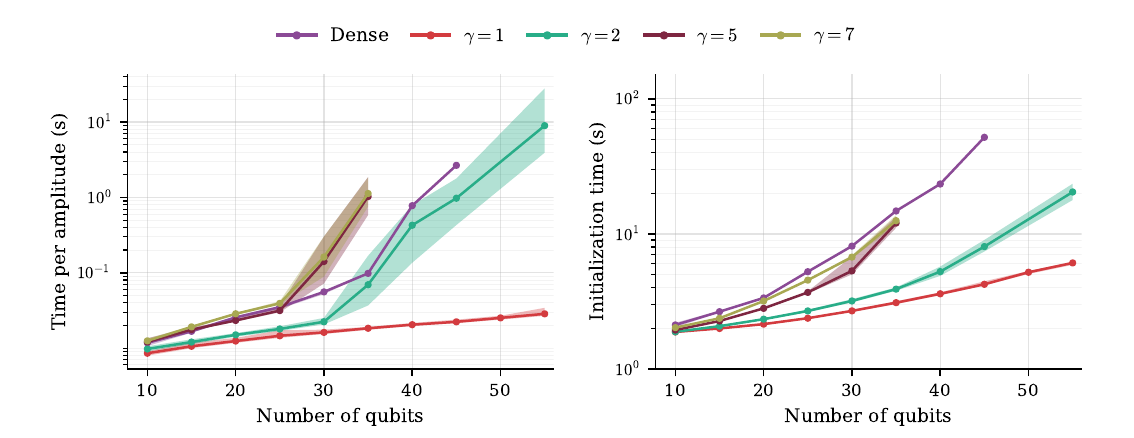} 
    \caption{(left) Wall-clock time to compute a single amplitude, as a function of the number of qubits, for each $\gamma$
        and for dense circuits (two-qubit gates applied on all possible pairs).
        The first function calls include JAX just-in-time (JIT) compilation overhead and are much slower than the later ones, so the time of each circuit is taken as the median over 10 computations of its $\ket{0}$ amplitude, excluding the circuit initialization. Each point is the median of these per-circuit times over the circuits of that size (each data point is  85-100 circuit instances), and the shaded regions show the 25/75$\%$ quartiles. (right) The initialization times required for the same computations. This is the time required to set up the $2^{n-l}$ circuits and their associated tensor networks after removing $n-l$ vertices. Although it scales exponentially in $n-l$, it is a one-time cost per circuit. So, when computing many amplitudes of a circuit, or while generating many samples, this overhead is minimal, even up to 54 qubits. } \label{fig:ampBenchmark}
    \end{figure*}

The computation times required for single amplitudes of different sparse IQP circuits
are given in Fig.~\ref{fig:ampBenchmark}, where we show in the left panel that, even for $\gamma=2$, which is considered to be the anti-concentration threshold~\cite{park2023complexityphasetransitionsinstantaneous,Shen_2026}, amplitudes of
up to 54-qubit IQP circuits can be computed in approximately ten seconds. $\gamma$ is the parameter that controls the density of the circuit; the higher the $\gamma$, the more two-qubit gates are involved. This benchmark was done on a single node with four 40GB VRAM GPUs, and the algorithm was implemented using JAX. We use the CoreHD algorithm~\cite{Zdeborov2016}
to find feedback vertex sets, and remove from the IQP circuit a few qubits from this set that have the highest degrees. The exact number of qubits to remove is the minimum number such that the tensor network contractions of the remaining $2^{n-l}$ circuits combined fit in the GPUs' memory. For a more detailed description of the algorithm and its implementation, we refer to Appendix~\ref{app:implementation}.

For the amplitude computations, there seem to be
two regions, expressed by different scaling factors. Above a certain number of qubits,
the time to compute an amplitude abruptly starts to scale with a higher exponent (still linear on the log scale, but with a steeper slope). We assume this to be an artifact of our parallelization technique.
Once our tensor networks are no longer able to fit in memory, the algorithm starts
to slice the tensor network and computes these slices in parallel.  We expect the
lower scaling factor to extend to higher numbers of qubits on systems with more VRAM, e.g., multi-node HPC clusters. The algorithm we developed can be considered HPC-ready,
meaning porting it to HPC systems would be straightforward. The scaling of the dense
circuits is much better than we expected, which we currently attribute to the heuristic
tensor network contraction path-finding procedure working better for dense circuits. Also, these results have not been fully optimized - with appropriate hyperparameter choices, we would expect to improve this plot to scale more \emph{linearly} for each fixed $\gamma$ (before and after the bends).

In Fig.~\ref{fig:ampBenchmark} (right), we plot the initialization times required. This
is the time required to set up the $2^{n-l}$ circuits and their associated tensor networks.
Although this scales exponentially, this is a one-time computation per circuit; that is, many different amplitudes of the same circuit can be computed with just one initialization. This is because the cost expressions of the amplitudes concerning different bitstrings are equivalent up to some single qubit $X$ gates, which can be seen as simply updating certain biases by $\pi$ in Eq.~\eqref{eq:amplitude}. Since this doesn't affect the structure of the underlying IQP graph, it does not alter the structure of the tensor networks to contract or change the number of nodes to remove. Since the initialization procedure is all about node removals and setting up the structure of these networks, the overall cost of this turns out to be a one-time cost.

We can see that the maximum time recorded in our experiments is around 1 minute, and when
we are computing many amplitudes of a circuit (or many samples), this overhead is
insignificant, at least for the number of qubits and $\gamma$ ranges considered here.
This is important for the empirical analysis of IQP circuits that we have done in
this work, and we see our approach being able to enable further large-scale empirical
investigations of IQP circuits.

\section{Verifiable Advantage Using Peaked IQP Circuits}
\label{sec:verifiable}
In this section, we discuss verifiable advantage experiments using peaked IQP circuits. Recall from Sec.~\ref{subsec:verifiable_quantum_supremacy} the two types of questions that can be posed in the context of verifiable advantage experiments using peaked circuits: given a circuit, is it peaked? Or given a peaked circuit, what are its peaks? In the remainder of this section, we show that for IQP circuits, both these questions can be answered classically efficiently, without the need for a quantum computer.
\subsection{Efficient Identification of Peaked IQP Circuits}

    As mentioned in Sec.~\ref{subsec:verifiable_quantum_supremacy}, one of the ways by which we can design a verifiable advantage experiment is one where a referee prepares circuits that are either peaked (have at least one probability outcome that has a probability scaling as $\Omega(1/\text{poly}(n))$) or anti-concentrated, and the advantage task is to identify these peaked circuits. In this section, we show that for IQP circuits, such a task can be solved classically efficiently.

    To solve the aforementioned task, we first introduce an efficient algorithm capable of estimating the collision probability of the output probability distribution of IQP circuits to additive precision. The full details of the algorithm are given in Appendix~\ref{app:sec:algorithm_to_estimate_collision_probability}. With high probability, the algorithm will produce an output $\hat{\mu}$ such that $|\mu - \hat{\mu} | < \epsilon $, where $\mu$ is the collision probability of the output distribution of an IQP circuit defined as 

    \begin{align}
        \mu = \sum \limits_{\boldsymbol{x}}p(\boldsymbol{x})^2 = \sum \limits_{\boldsymbol{x}} \left| \bra{\boldsymbol{x}} H^{\otimes n} D H^{\otimes n} \ket{\boldsymbol{0}} \right|^4
    \end{align}
    using classical computational cost scaling as $O(\text{poly}(n)/\epsilon^2)$.

    For any peaked circuit, the collision probability will also scale as $\Omega(1/\text{poly}(n))$, since there is at least one probability outcome that is polynomially large. In contrast, anti-concentrated circuits have a collision probability that is exponentially small~\cite{Shen_2026}. Hence, if we use the algorithm described in Appendix~\ref{app:sec:algorithm_to_estimate_collision_probability} on an IQP circuit, with additive precision $O(1/\mathrm{poly}(n))$, then we may use $\epsilon$-distinguishability from 0 to correctly identify if our circuit is peaked or not.

\subsection{Finding Peaks from Marginal Estimates}

    We now turn our attention to the second proposal of verifiable advantage: given a peaked circuit, what are its peaks?
    
    It turns out that this problem is solvable classically in polynomial time for peaked IQP circuits using marginal probabilities, i.e.\ the probabilities that the measurement outcome belongs to a subset of bitstrings with certain bits fixed to be 0 or 1.
    We first show that IQP circuits with continuous angles admit an efficient additive approximation algorithm for computing the marginal probabilities, which Ref.~\cite{Pashayan2020fromestimationof} refers to as a poly-box. We provide the details of the importance-sampling-based algorithm in Appendix~\ref{app:sec:marginal_probability}.
    
    Although being able to estimate the marginals up to polynomial additive error is not sufficient to sample from the circuit in general, the problem of finding peaks is an easier task. In fact, all inverse polynomially large peaks of an IQP circuit can be found in polynomial time, which implies that only polynomial advantage is possible with peaked IQP circuits.

\begin{theorem}[\cite{schwarz2013simulatingquantumcircuitssparse}, Theorem 10]
\label{th:schwarz}
Let $\mathcal{P}$ be the probability distribution defined by $p: \{0,1\}^n \to [0,1]$ on bitstrings of length $n$. Let $\mathcal{P}_m$ denote the marginal probability distribution of the first $m$ bits, for every $m$ ranging from $1$ to $n$ (with $\mathcal{P}_n \equiv \mathcal{P}$). Suppose that all distributions $\mathcal{P}_m$ are additively approximable, meaning that for every
$\epsilon, \eta > 0$ there is a randomized classical algorithm that can, with success probability at least $1-\eta$, approximate individual probabilities up to error $\epsilon$ in time $\mathrm{poly}(n,\frac{1}{\epsilon}, \log \frac{1}{\eta})$. Then the following holds: given $\alpha, \delta > 0$, there exists a randomized classical algorithm with runtime $\mathrm{poly}(n, \frac{1}{\alpha}, \log \frac{1}{\delta})$ which outputs a list $L = \{ \boldsymbol{x}^1, \ldots , \boldsymbol{x}^l \}$ where $l \leq 2/\alpha$ and where each $\boldsymbol{x}^i$ is an $n$-bitstring such that, with probability at least $1 - \delta$:
\begin{enumerate}[label=(\alph*)]
\item for all $\boldsymbol{y} \in L$, it holds that $p(\boldsymbol{y}) \geq \frac{\alpha}{2}$,
\item every $n$-bitstring $\boldsymbol{x}$ satisfying $p(\boldsymbol{x}) \geq \alpha$ belongs to $L$.
\end{enumerate}
\end{theorem}

    The algorithm can be applied to a peaked IQP circuit to find the peaks that have probability above $\alpha$ in polynomial time, evaluating up to $2n/\alpha$ marginal probabilities.
    
    If the probabilities of $K$ peaks satisfy $1/\alpha \in O(K)$, then as the required additive precision for the marginal probabilities is $\alpha/4$, one has that the algorithm using the technique from Appendix~\ref{app:sec:marginal_probability} has to sample $O(K^3)$ values in total with a fixed number of qubits. By contrast, a quantum computer needs only $O(K \log K)$ samples to find all $K$ peaks. The exact difference between quantum and classical runtimes depends on how the number of peaks scales with the number of qubits, as well as how efficiently the quantum circuit can be implemented compared to classical computation of the diagonal elements.

\section{Discussion and Conclusion}
\label{sec:conclusion}

In this work, we have shown that the XEB cannot be assumed to be a reliable certificate of quantum advantage
for sparse IQP circuits, for conditions achievable by current and forthcoming devices. We do this by introducing two classical heuristic spoofers, which illustrate the trade-off between classical cost and score. The MPS spoofer is efficient and already outperforms the XEB measured on IQM \texttt{Emerald}. Our results suggest that a convincing hardware demonstration will require gate fidelities that are much higher than state-of-the-art, making it unsuitable for supremacy experiments for near-term hardware.

The few-amplitude spoofer is not
efficient but remains practically implementable, and reaches XEB values higher than the ideal value over the same range. Since this spoofer is computationally cheaper than producing classically valid samples, this pushes the regime for a fault-tolerant supremacy demonstration into logical qubit numbers where a single amplitude calculation becomes infeasible.

Every XEB score we report relies on computing exact output probabilities. We present two methods for this based on conditioning the interaction graph on a subset of vertices. Our tensor network method benefits from the ready availability of advanced contraction tools, while the iterative approach illustrates the cost reduction in terms of evaluations of exponentials over the basic independent-set method of Codsi and van de Wetering~\cite{Codsi2023RGraphs}. In both methods, the number of conditioned nodes determines the
exponential part of the cost: for the iterative marginalization method this is the size of the feedback vertex set, while the tensor network method can condition on fewer vertices at the price of a contraction cost that grows with the treewidth of the remaining graph. Both the size of the feedback vertex set and the treewidth grow with the density of the
interaction graph, so circuits with more entangling gates lead to a higher exponential runtime of either algorithm. As these methods also underpin the few-amplitude spoofer, one could try to increase the density to the advantage of a quantum implementation; however, without error correction, these gates also contribute to the loss in fidelity, meaning the feasibility
of both sampling quantumly and classically is controlled by the same underlying factor.

Even though the methods above work well in practice for sparse graphs of limited size, for larger or denser graphs the computation of amplitudes remains a hard task. An advantage experiment based on the XEB is therefore unverifiable beyond
classically simulable sizes without relying on extrapolation techniques, and therefore a target for further spoofing attacks. This motivates finding a verifiable advantage setup, and for that we examine \emph{peaked} IQP circuits, for which we show an efficient identification method based on the collision probability, as well as that peaks can be located classically from marginal estimates in
polynomial time. This means that peaked IQP circuits can offer at most a polynomial
advantage (Sec.~\ref{sec:verifiable}).

While in this work we show that our efficient spoofer can outperform current and likely immediate future hardware, our comparison is not exhaustive; we do not consider alternative modalities with different connectivities and fundamental physical error limits. However, we note there is still room for further improvement of our MPS approach, such as taking higher-order local correlations into account. A more comprehensive scaling analysis of this approach would be instrumental in determining the final hardware requirements.

From a quantum perspective, it remains interesting to see if another family of IQP circuits can be chosen to be more competitive with the spoofers’ performance and thus reduce the hardware performance required for an advantage-style demonstration. Note that the MPS spoofer presented in this work can be adapted for other families of IQP circuits, if we instead use only the estimates of $\rho^{(i)}$ up to additive precision. This follows from using the algorithm in Appendix~\ref{app:sec:pauli} to estimate local expectations, rather than the exact approach valid for sparse circuits. It is a topic for future work to understand in what circumstances it remains an effective spoofer. Any alternative IQP family chosen should also be designed to inhibit the performance of the exact sampling algorithms presented here, although this would again run into the central tension between difficulty and verification present in other sampling-based claims.

Although our results here show peaked IQP circuits can only produce a polynomial verifiable advantage, once prefactors and practical implementations are incorporated into the analysis, this may be sufficient for a wall-time advantage. In particular, the fast gates of superconducting hardware may prove crucial. The alternative would be to use a protocol based on a secret-hiding approach such as the one in Ref.~\cite{Bremner2025}, although to the best of the authors’ knowledge there is no proposal which has both strong security guarantees and is practical on near-term devices.

\section*{Acknowledgments}
We thank Miha Papic for discussions on circuit fidelity approximations under the assumption of incoherent noise.

\textbf{Funding.} The research was supported in part by the German
Federal Ministry of Research, Technology and Space,
funding program Quantum Systems, via the project Q
GeneSys, grant number 13N17389 (IQM) and 13N17387 (OTH).

\section*{AI Disclosure Statement}
We used Claude Opus
5.5 (Anthropic) for assistance with parts of the code leading to our numerical experiments and the editing of this manuscript, including the generation of the graphs. In Appendix~\ref{app:formula}, the final formulation of the admissible sets as forests and the technique for evaluating Eq.~\eqref{eq:formulan} were refined in conversation with AI. In Appendix~\ref{app:implementation}, early drafts of Fig.~\ref{fig:compAmp} and Pseudocode~\ref{alg:tnAmp} were created with AI assistance. All AI-assisted outputs were reviewed and verified by the authors, who take full responsibility for the scientific content
of this work.

\section*{Author contributions}
M.P. derived the iterative marginalization method, designed the numerical
experiments, performed the runs
on IQM quantum hardware, produced most figures,
and wrote and edited most of the manuscript with input from all authors. A.B. developed the spoofers, the tensor network contraction method and the
identification of peaked IQP circuits, derived the analytical results in Appendices~\ref{app:sec:qubit_removal_without_ZX_calculus}--\ref{app:sec:marginal_probability} and wrote the corresponding sections.
T.K. and W.M. developed a framework for running the tensor network contraction method on GPU-based computing
clusters and performed the corresponding large-scale numerical experiments to compute the exact amplitudes for all XEB scores and for benchmarking the method, and wrote the corresponding sections.
M.L. wrote the related works section.
O.H. identified and analyzed the arguments for locating peaks in IQP circuits and wrote the corresponding section.
T.C., M.L. and A.B. conceived the project, and T.C. supervised the work.
All authors reviewed and edited the manuscript.

\bibliographystyle{naturemag-doi}
\bibliography{references}

\clearpage
\onecolumngrid
\appendix

\makeatletter
\renewcommand{\thesubsection}{\thesection.\arabic{subsection}}
\renewcommand{\thesubsubsection}{\thesubsection.\alph{subsubsection}}
\renewcommand{\p@subsection}{}
\renewcommand{\p@subsubsection}{}

\let\orig@addcontentsline\addcontentsline
\renewcommand{\addcontentsline}[3]{%
  \def\@tempa{#1}\def\@tempb{toc}%
  \ifx\@tempa\@tempb
    \orig@addcontentsline{apc}{#2}{#3}%
  \else
    \orig@addcontentsline{#1}{#2}{#3}%
  \fi}
\makeatother

\clearpage
\onecolumngrid

\begin{center}
  {\large\bfseries Appendix for\\[2pt]
  ``Raising the Bar for IQP-based Experimental Quantum Advantage''\par}

\end{center}
\vspace{1em}

\makeatletter
{\let\addcontentsline\@gobblethree
 \section*{Contents}}
\@starttoc{apc}
\makeatother

\section{Notations and Definitions}
Here we introduce the notations that we use throughout the paper. $\ket{x}$ is a single-qubit standard basis vector for $x \in \{ 0,1\}$, while $ \ket{\boldsymbol{x}}$ is an $n$-qubit standard basis vector, with $\boldsymbol{x} = x_1 x_2 \dots x_n$ being an $n$-bitstring, and $n$ will either be explicitly defined or understood from the context. Similar notations for $\ket{+}$ and $\ket{\boldsymbol{+}}$. $\{ 0,1\} ^ n$ is the set of all $n$-bitstrings. For any matrix $A$, $\| A\|_F \coloneqq \sqrt{ \sum \limits_{ij} | A_{ij} |^2}$ is the Frobenius norm.

\section{Additional XEB Results}
\label{app:xeb}

\begin{figure}[tbh] 
    \centering
    \includegraphics[width=\textwidth]{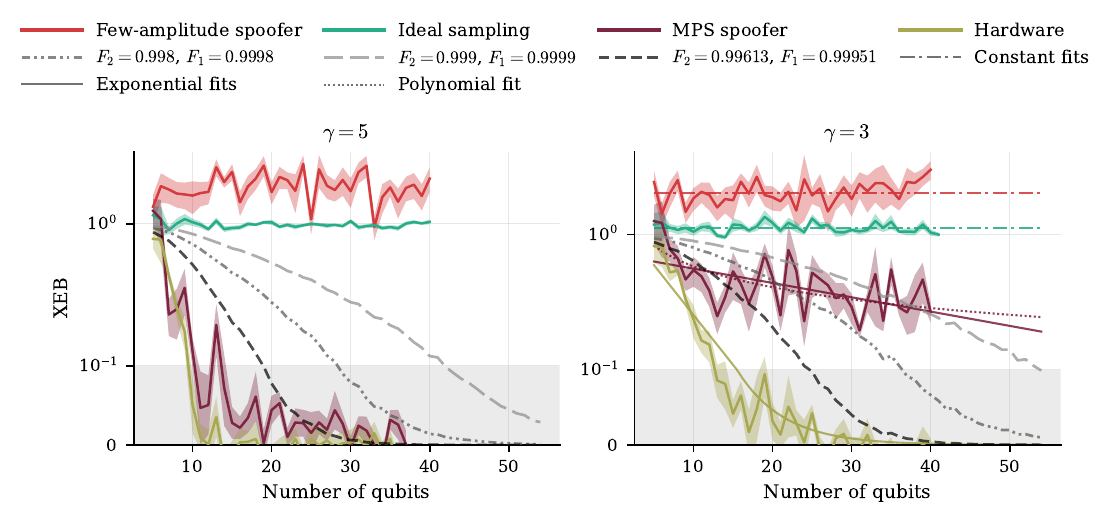}
    \caption{(left) XEB as a function of the number of qubits $n$ for random IQP circuits with $\gamma = 5$, with the same
        samplers and idealized XEB scaling $\approx F_1^{\#1q}F_2^{\#2q}$ as in Fig.~\ref{fig:xeb}: each point is the mean over 10 circuits for each $n$,
        with the shaded bands showing $\pm$ one standard error of the mean. Again, we use linear plotting below $10^{-1}$ (gray band) and logarithmic above. (right) A reproduction of the XEB plot with $\gamma = 3$. Here, we have used constant fits for ideal sampling and the few-amplitude spoofer ($1.116$ and $2.032$, respectively). For the MPS spoofer, we have used polynomial ($1.878 \cdot n ^ {-0.511}$) as well as exponential fits ($0.7115 \cdot 0.976^n$) to compare possible scaling behavior. For the hardware, we have used an exponential fit ($ 1.382 \cdot 0.844 ^ n$) for the range of qubits 5-25 where the XEB remains above zero.} \label{fig:additional_xeb}
    \end{figure}

Figure~\ref{fig:additional_xeb} (left) shows our XEB results for circuits with $\gamma = 5$, in the same format as Fig.~\ref{fig:xeb}. This is also an anti-concentrated scenario, and we see the ideal samples remain close to 1. As for $\gamma = 3$, our few-amplitude spoofer consistently outperforms the ideal by a large margin. Comparing the performance of the MPS spoofer and the hardware is more difficult in this case, primarily due to the high variance of the estimates caused by our finite data (10 circuits, 400 samples per circuit). Since both the hardware (due to increased gate count, and thus noise) and the MPS values (likely due to the increased entanglement) achieve lower scores, this variance has a greater relative impact (being an additive error). The idealistic hardware scaling (the dashed lines of Fig.~\ref{fig:additional_xeb} (left)) offers a more optimistic scenario than that in the case of $\gamma=3$ (Fig.~\ref{fig:xeb}); however, the gap between this simplistic noise model and the actual hardware performance means more careful analysis is required. 

In Fig.~\ref{fig:additional_xeb} (right), we have plotted the same data as in Fig.~\ref{fig:xeb}, but with different kinds of curves fitted. For the MPS spoofer, we have used a polynomial ($1.878 \cdot n ^ {-0.511}$) as well as an exponential fit ($0.7115 \cdot 0.976^n$) to compare possible scaling behavior. For the hardware, we have used an exponential fit ($ 1.382 \cdot 0.844 ^ n$). We have used constant fits for ideal sampling and the few-amplitude spoofer ($1.116$ and $2.032$, respectively). Regarding the MPS spoofer, even with an exponential fit, it outperforms the hardware as well as the idealistic noise model, especially in larger qubit ranges.

\section{The Iterative Marginalization Method for IQP Amplitude Computation}
\label{app:formula}

In this appendix we present a detailed description of the iterative marginalization
method for IQP amplitudes introduced in Sec.~\ref{subsec:formula}. We develop
the method by means of two examples and a final generalization. The first
example shows what we call \emph{the formula of first order}, a rewriting
of the amplitude expression in Eq.~\eqref{eq:amplitude} that we identify with the
basic method in Ref.~\cite{Codsi2023RGraphs}, involving a maximum
independent set, but without ZX-calculus. The second example goes one step
further by involving a new \emph{compatible} independent set, and introduces
\emph{marginalization factors}. Finally, we generalize the framework to
arbitrary order, show how to marginalize over the nodes of any forest in the graph, and provide an implementation as pseudocode in
Pseudocode~\ref{pseudocode1}.

First, a useful definition: given a subset of nodes $R \subseteq V$ of a graph $G = (V,E)$, we define a restricted version of the phase function in Eq.~\eqref{eq:phase-function} that collects the phase terms involving only nodes of $R$
\begin{equation}
    \phi_R = \sum_{j \in R} b_j z_j + \sum_{(k,\ell) \in E(R)} w_{k\ell} z_k z_\ell ,
    \label{eq:phir}
\end{equation}
where $E(R) \subseteq E$ denotes the set of edges with both endpoints in $R$,
so that $\phi_V = \phi$ in Eq.~\eqref{eq:phase-function} and $\phi_R$ depends only on the bits of $R$. We will refer to $R$ as the \emph{remaining} set, the set of nodes not (yet) marginalized over. For a node $a \notin R$, let
\begin{equation}
    \psi_a = b_a z_a + \sum_{k \in R} w_{ak} z_a z_k
    \label{eq:psia}
\end{equation}
collect the phase terms that involve $a$ and nodes of $R$, so that
$\phi_{R \cup \{a\}} = \psi_a + \phi_R$. The dependence on
$\boldsymbol{z}$ is left implicit.

\begin{example}
Consider the graph $G^{(1)} = (V^{(1)}, E^{(1)})$ of Fig.~\ref{fig:graph1} (a),
and write $V = V^{(1)}$, $E = E^{(1)}$.

\begin{figure*}[htbp]
\centering

\subfloat[Graph $G^{(1)} = (V^{(1)}, E^{(1)})$.\label{fig:full}]{%
\begin{tikzpicture}[scale=0.7, transform shape,
    m1node/.append style={draw=cMone, fill=cMone!15},
    m2node/.append style={draw=cMthree, fill=cMthree!15},
    rnode/.append style={draw=cMtwo, fill=cMtwo!15},
    medge/.style={edge, line width=1.2pt},          %
]

\draw[group, draw=black!35] (2.5, -4.6) rectangle (8.6, 5.3);
\node[font=\large, below, text=black!35] at (5.55, -4.6) {$R_1$};

\draw[group, draw=cMone] (-1.4, -3.8) rectangle (0.8, 3.8);
\node[font=\large, above, text=cMone] at (-0.3, 3.8) {$M_1$};

\draw[group, draw=cMthree] (2.7, -4.4) rectangle (4.3, 4.4);
\node[font=\large, above, text=cMthree] at (3.5, 4.4) {$M_2$};

\draw[group, draw=cMtwo] (6.2, -2.5) rectangle (8.4, 2.5);
\node[font=\large, above, text=cMtwo] at (7.3, 2.5) {$R_2$};

\node[m1node, label={left:$b_0$}] (n0) at (0,  3) {$0$};
\node[m1node, label={left:$b_1$}] (n1) at (0,  1) {$1$};
\node[m1node, label={left:$b_2$}] (n2) at (0, -1) {$2$};
\node[m1node, label={left:$b_3$}] (n3) at (0, -3) {$3$};

\node[m2node, label={above:$b_4$}] (n4) at (3.5,  3.3) {$4$};
\node[m2node, label={below:$b_5$}] (n5) at (3.5, -3.3) {$5$};

\node[rnode, label={right:$b_6$}] (n6) at (7,  1.5) {$6$};
\node[rnode, label={right:$b_7$}] (n7) at (7, -1.5) {$7$};

\draw[redge] (n0) -- node[wlabel, pos=0.25, sloped] {$w_{07}$} (n7);
\foreach \i in {1,2,3} {
    \draw[redge] (n\i) -- node[wlabel, pos=0.15, sloped] {$w_{\i 7}$} (n7);
}
\draw[redge] (n1) -- node[wlabel, pos=0.5, sloped] {$w_{16}$} (n6);
\foreach \i in {4,5} {
    \draw[redge] (n\i) -- node[wlabel, pos=0.5, sloped] {$w_{\i 7}$} (n7);
}
\draw[redge] (n6) -- node[wlabel] {$w_{67}$} (n7);

\draw[medge] (n0) -- node[wlabel, pos=0.45, sloped, above] {$w_{04}$} (n4);
\draw[medge] (n1) -- node[wlabel, pos=0.6, sloped]        {$w_{14}$} (n4);
\draw[medge] (n2) -- node[wlabel, pos=0.35, sloped]        {$w_{25}$} (n5);

\end{tikzpicture}%
}%
\hspace{5em}%
\subfloat[Connections between $M_1$ and $M_2$.\label{fig:m1m2}]{%
\begin{tikzpicture}[scale=0.7, transform shape,
    medge/.style={edge, line width=1.2pt},
]

\draw[group, draw=cMone] (-1.4, -3.8) rectangle (0.8, 3.8);
\node[font=\large, above, text=cMone] at (-0.3, 3.8) {$M_1$};

\draw[group, draw=cMthree] (2.7, -4.4) rectangle (4.3, 4.4);
\node[font=\large, above, text=cMthree] at (3.5, 4.4) {$M_2$};

\node[neuron, draw=cMone, fill=cMone!15, label={left:$b_0$}] (n0) at (0,  3) {$0$};
\node[neuron, draw=cMone, fill=cMone!15, label={left:$b_1$}] (n1) at (0,  1) {$1$};
\node[neuron, draw=cMone, fill=cMone!15, label={left:$b_2$}] (n2) at (0, -1) {$2$};
\node[neuron, draw=cMone, fill=cMone!15, label={left:$b_3$}] (n3) at (0, -3) {$3$};

\node[neuron, draw=cMthree, fill=cMthree!15, label={above:$b_4$}] (n4) at (3.5,  3.3) {$4$};
\node[neuron, draw=cMthree, fill=cMthree!15, label={below:$b_5$}] (n5) at (3.5, -3.3) {$5$};

\draw[medge] (n0) -- node[wlabel, pos=0.5, sloped, above] {$w_{04}$} (n4);
\draw[medge] (n1) -- node[wlabel, pos=0.5, sloped]        {$w_{14}$} (n4);
\draw[medge] (n2) -- node[wlabel, pos=0.5, sloped]        {$w_{25}$} (n5);

\node[neuron, dashed, draw=cMthree, fill=cMthree!5] (n6) at (3.5, 0) {$6$};
\draw[medge, dashed] (n1) -- (n6);

\end{tikzpicture}%
}

\caption{Graph $G^{(1)} = (V^{(1)}, E^{(1)})$ with node biases and edge weights, used to illustrate the compatibility conditions for iterative marginalization.
(a) The full graph, with the independent sets $M_1$ (blue) and $M_2$ (green)
used in the first two examples, the remaining set
$R_2 = V^{(1)} \setminus (M_1 \cup M_2)$ (orange), and the box marking
$R_1 = V^{(1)} \setminus M_1 = M_2 \cup R_2$ (gray). Thick edges connect nodes
of $M_1$ and $M_2$; these are the edges subject to the compatibility
condition in Eq.~\eqref{eq:M2constraint}. Although $G^{(1)}$ is the graph of
Fig.~\ref{fig:graph2_main} in the main text with the edge $(4,6)$ removed, node 6 cannot be added to $M_2$ despite there being no direct connections, due to the compatibility conditions. (b) The
connections between $M_1$ and $M_2$ in isolation. Each node of $M_1$ may
connect to at most one node of $M_2$, hence node 6 (dashed) cannot belong to
$M_2$.}
\label{fig:graph1}
\end{figure*}
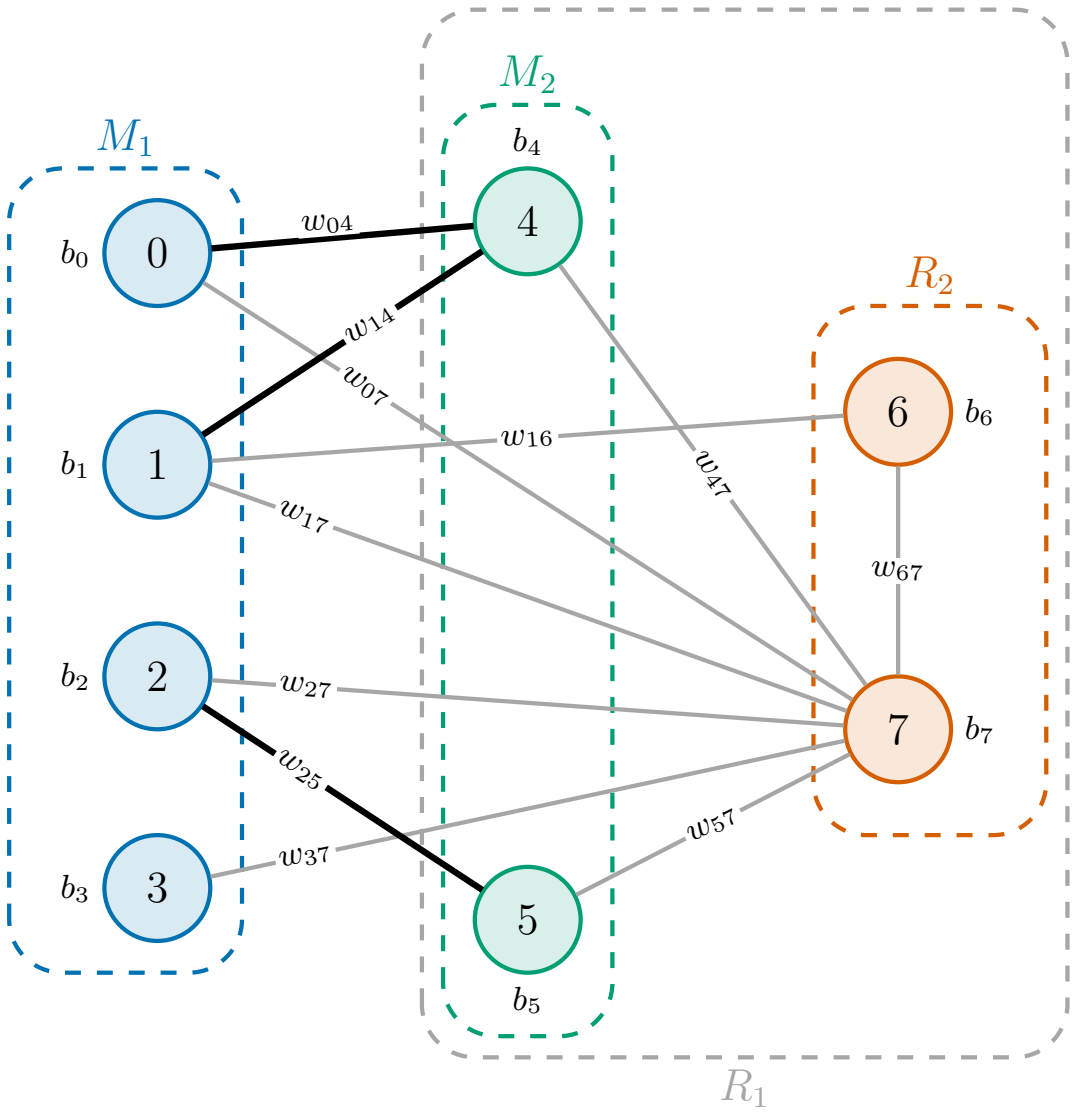
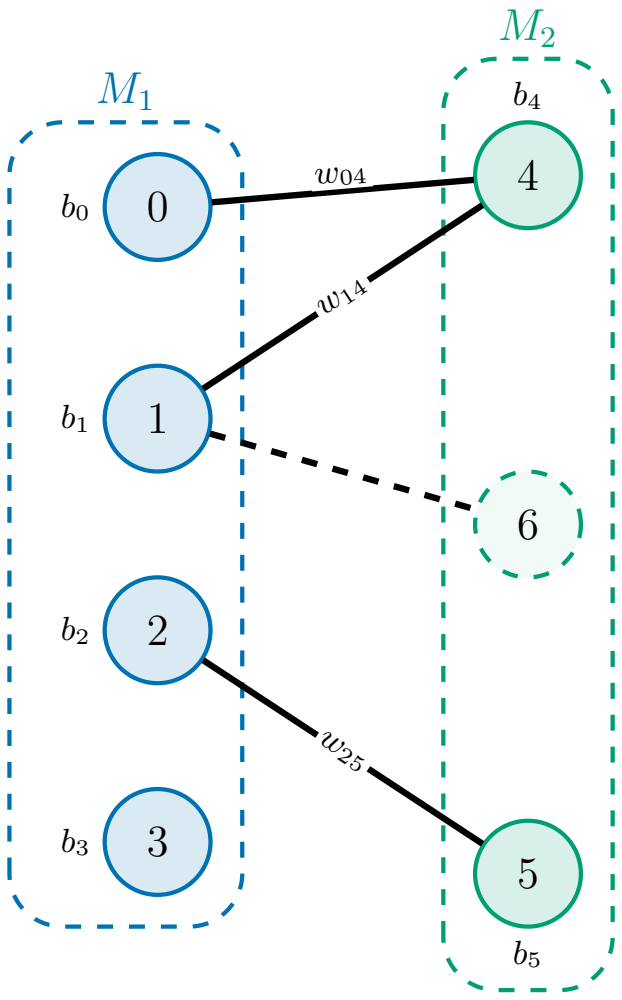

We pick node $0$ and marginalize explicitly over its bit $z_0$. With
$R = V \setminus \{0\}$ in Eqs.~\eqref{eq:phir} and~\eqref{eq:psia}, the
phase of Eq.~\eqref{eq:phase-function} splits as $\phi = \psi_0 + \phi_R$,
and only $\psi_0$ depends on $z_0$. By rearranging terms and summing explicitly over $z_0$ in
Eq.~\eqref{eq:amplitude} we get
\begin{equation}
  A(\boldsymbol{x}) = \frac{1}{2^{|V|}} \sum_{\boldsymbol{z} \in \{0,1\}^{|V|-1}}
    (-1)^{\boldsymbol{x} \cdot \boldsymbol{z}}
    \left[ 1 + (-1)^{x_0} \exp\bigl(i\psi_0 \bigr|_{z_0 = 1}\bigr) \right]
    \exp(i\phi_{R}),
\label{eq:formula01}
\end{equation}
where, with a slight abuse of notation, $\boldsymbol{x}$ and $\boldsymbol{z}$
no longer contain the entry of node $0$.

To further simplify this expression, we repeat the same procedure again with a node that is not adjacent to 0, such as 1, whose bit $z_1$ appears
only in $\phi_R$, and not also in $\psi_0 \bigr|_{z_0 = 1}$, which would be the case for a node adjacent to 0, such as 4 or 7. More
generally, the nodes of an independent set $M_1$ can all be marginalized
like this; here we take the maximum independent set $M_1 = \{0,1,2,3\}$.
With $R = R_1 = V \setminus M_1$ we arrive at the formula of first order
\begin{equation}
  A(\boldsymbol{x}) = \frac{1}{2^{|V|}} \sum_{\boldsymbol{z} \in \{0,1\}^{|R_1|}}
    (-1)^{\boldsymbol{x} \cdot \boldsymbol{z}}
    \prod_{j \in M_1} \left[ 1 + (-1)^{x_j} \exp\bigl(i\psi_j \bigr|_{z_j = 1}\bigr) \right]
    \exp(i\phi_{R_1}).
\label{eq:formula1}
\end{equation}
\end{example}

\begin{example}
Consider again the graph $G^{(1)}$ of Fig.~\ref{fig:graph1} (a), with
$M_1 = \{0,1,2,3\}$, so that the amplitude is given by
Eq.~\eqref{eq:formula1} with $R_1 = \{4,5,6,7\}$. Since $M_1$ is a maximum
independent set, every node of $R_1$ is adjacent to $M_1$, so marginalizing
over a further node necessarily involves factors of $M_1$, and leads to
nested factors. We consider the independent set $M_2 = \{4,5\}$ and the corresponding remaining set $R_2 = V \setminus (M_1 \cup M_2)$. For $a \in M_1$ we take
$R = R_1$, and for $a \in M_2$ we take $R = R_2$ in Eq.~\eqref{eq:psia}, and
define the \emph{marginalization factors} of orders $0$, $1$ and $2$ as
$g(0,a) = \exp(i\psi_a)$,
\begin{align}
    g(1,a) &= \sum_{z_a=0}^{1} (-1)^{x_a z_a}\, g(0,a)
            = 1 + (-1)^{x_a}\, g(0,a)\bigr|_{z_a=1} , \quad a \in M_1 ,
    \label{eq:g1} \\
    g(2,a) &= \sum_{z_a=0}^{1} (-1)^{x_a z_a}
              \left[ \prod_{j \in M_1 \cap N(a)} g(1,j) \right] g(0,a) ,
              \quad a \in M_2 ,
    \label{eq:second-order-term}
\end{align}
where $N(a)$ denotes the set of neighbors of $a$. The order counts the
nested marginalizations contained in a factor. The factors $g(1,j)$ are
precisely those of Eq.~\eqref{eq:formula1}, which therefore reads
\begin{equation}
  A(\boldsymbol{x}) = \frac{1}{2^{|V|}} \sum_{\boldsymbol{z} \in \{0,1\}^{|R_1|}}
    (-1)^{\boldsymbol{x} \cdot \boldsymbol{z}}
    \left[ \prod_{j \in M_1} g(1,j) \right] \exp(i\phi_{R_1}).
\label{eq:formula1m}
\end{equation} 

We pick node $4$ in $M_2$. Its bit appears in the factors $g(1,0)$ and $g(1,1)$ of its
neighbors in $M_1$, in $(-1)^{x_4 z_4}$, and in
$\exp(i\phi_{R_1})$. Rearranging terms and summing explicitly over $z_4$ collects exactly these terms into $g(2,4)$. Doing the same procedure with node 5 in $M_2$ yields the term $g(2,5)$. The amplitude expression now reads

\begin{equation}
    A(\boldsymbol{x}) = \frac{1}{2^{|V|}} \sum_{\boldsymbol{z} \in \{0,1\}^{|R_2|}}
    (-1)^{\boldsymbol{x} \cdot \boldsymbol{z}}
    \left[ \prod_{a \in M_2} g(2,a) \right]
    \left[ \prod_{j \in M_1 \setminus N(M_2)} g(1,j) \right] \exp(i\phi_{R_2}) ,
\label{eq:formula2}
\end{equation}
which is the formula of second order, with $R = R_2 = V \setminus (M_1 \cup M_2)$. We use the notation for the neighbors of a set $N(M_2) = \bigcup_{a \in M_2} N(a)$.

For this to work, it is necessary that the new set $M_2$ is not only independent but also verifies the compatibility condition that each node of $M_1$ is connected to at most one node of $M_2$, that is, 
\begin{equation}
    |N(j) \cap M_2| \le 1 \quad \forall\, j \in M_1 .
    \label{eq:M2constraint}
\end{equation}
To illustrate this we look at node $6$ (Fig.~\ref{fig:graph1} (b)). It cannot be treated in the same way as the nodes of $M_2$, although it is not adjacent to them: it is adjacent to node $1$ in $M_1$, whose factor is already inside
$g(2,4)$, so summing over $z_6$ would nest one factor of order $2$ inside
another, which is not of the form of Eq.~\eqref{eq:second-order-term}. The compatibility condition guarantees that each factor $g(1,j)$ enters at most one factor of order $2$. A node of
$M_2$ may still be connected to several nodes of $M_1$, as node $4$ is, and
a node of $M_1$ may be connected to none, as node $3$ is
(Fig.~\ref{fig:graph1} (b)).

\end{example}

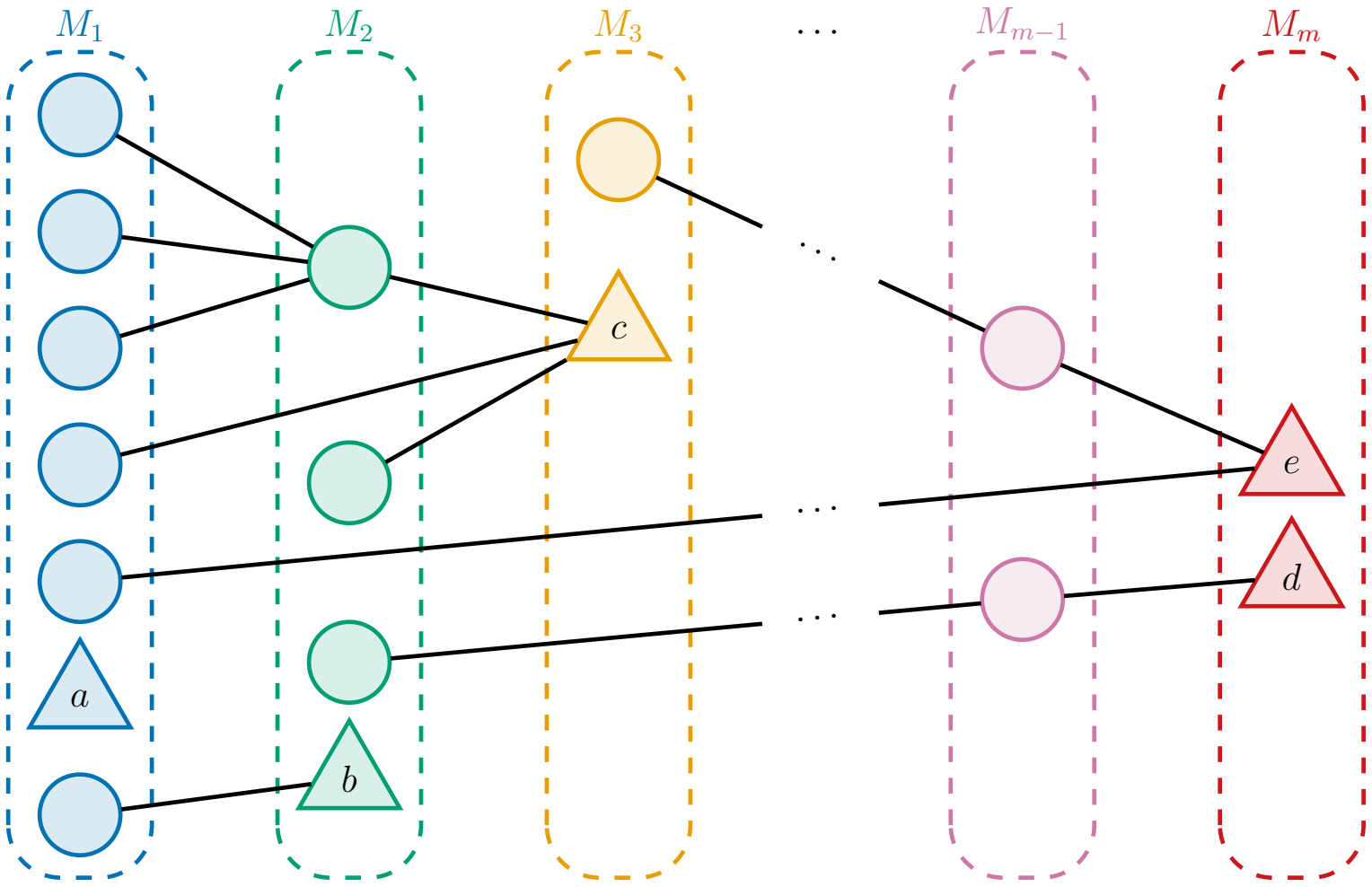
\begin{figure*}[htbp]
\centering
\resizebox{0.6\columnwidth}{!}{%
\begin{tikzpicture}[scale=0.6, transform shape,
                    neuron/.append style={minimum size=0.9cm}]

\foreach \x/\name/\c in {0/M_1/cMone, 3/M_2/cMthree, 6/M_3/cMm,
                         10.5/M_{m-1}/cMmone, 13.5/M_m/cFA} {
    \draw[group, draw=\c] (\x-0.8, -4.6) rectangle (\x+0.8, 4.6);
    \node[font=\large, above, text=\c] at (\x, 4.6) {$\name$};
}
\node[font=\large, above] at (8.25, 4.6) {$\cdots$};

\node[setnode=cMone]  (m10) at (0,  3.9) {};
\node[setnode=cMone]  (m11) at (0,  2.6) {};
\node[setnode=cMone]  (m12) at (0,  1.3) {};
\node[setnode=cMone]  (m13) at (0,  0.0) {};
\node[setnode=cMone]  (m14) at (0, -1.3) {};
\node[rootnode=cMone] (ra)  at (0, -2.6) {$a$};
\node[setnode=cMone]  (m15) at (0, -3.9) {};

\node[setnode=cMthree]  (m20) at (3,  2.2) {};
\node[setnode=cMthree]  (m21) at (3, -0.2) {};
\node[setnode=cMthree]  (m22) at (3, -2.2) {};
\node[rootnode=cMthree] (rb)  at (3, -3.5) {$b$};

\node[setnode=cMm]  (m30) at (6,  3.4) {};
\node[rootnode=cMm] (rc)  at (6,  1.5) {$c$};

\node[setnode=cMmone] (mu) at (10.5,  1.3) {};
\node[setnode=cMmone] (mv) at (10.5, -1.5) {};

\node[rootnode=cFA] (re) at (13.5,  0)    {$e$};
\node[rootnode=cFA] (rd) at (13.5, -1.25) {$d$};

\draw[edge] (m10) -- (m20);
\draw[edge] (m11) -- (m20);
\draw[edge] (m12) -- (m20);
\draw[edge] (m20) -- (rc);
\draw[edge] (m13) -- (rc);
\draw[edge] (m21) -- (rc);   %

\draw[edge] (m15) -- (rb);

\draw[edge] (m30) -- (7.6, 2.653);
\node[font=\large, rotate=-25.0] at (8.25, 2.35) {$\cdots$};
\draw[edge] (8.9, 2.047) -- (mu);

\draw[edge] (m22) -- (7.6, -1.771);
\node[font=\large, rotate=5.3] at (8.25, -1.71) {$\cdots$};
\draw[edge] (8.9, -1.649) -- (mv);

\draw[edge] (m14) -- (7.6, -0.568);
\node[font=\large, rotate=5.5] at (8.25, -0.506) {$\cdots$};
\draw[edge] (8.9, -0.443) -- (re);

\draw[edge] (mu) -- (re);
\draw[edge] (mv) -- (rd);

\end{tikzpicture}
}
\caption{Example of a family of sets $M_1, \dots, M_m$ satisfying the
conditions of independence and compatibility, Eq.~\eqref{eq:Mnconstraint}, with
each set in its own color. Triangles mark the nodes without a neighbor in
the later sets, which form the sets $M_r'$ of Eq.~\eqref{eq:miprime}. Their
marginalization factors, here
$g(m,e)\, g(m,d) \cdots g(3,c)\, g(2,b)\, g(1,a)$, are the ones appearing
explicitly in the formula of order $m$, Eq.~\eqref{eq:formulan}; the factors
of all other nodes are nested inside the factor of their parent,
Eq.~\eqref{eq:nth-order-term}. The marginalized nodes form a forest, each
tree having one triangle as its root.}
\label{fig:graphn}
\end{figure*}

\medskip
\noindent\textbf{Generalization to arbitrary order.} The two examples extend directly to a family of disjoint sets $M_1, \dots, M_m \subseteq V$. For $r = 0, \dots, m$, let $R_r = V \setminus (M_1 \cup \dots \cup M_r)$ be the
remaining set after the first $r$ sets have been marginalized, with $R_0 = V$ and $M_0 = \emptyset$, and for $a \in M_r$ take $R = R_r$ in the corresponding phase terms of Eq.~\eqref{eq:psia}. Each
set must be independent, as in the first example, and compatible with all
earlier sets, generalizing Eq.~\eqref{eq:M2constraint}: each node is
connected to at most one node in the later sets,
\begin{equation}
    \Bigl| N(a) \cap \bigcup_{k > r} M_k \Bigr| \leq 1
    \quad \forall\, a \in M_r , \quad r = 1, \dots, m-1 .
    \label{eq:Mnconstraint}
\end{equation}
If a node $a \in M_r$ has such a neighbor, we call it the \emph{parent}
$\mathrm{p}(a)$ of $a$, and the neighbors of $a$ in earlier sets are its
\emph{children}, $\mathrm{ch}(a) = N(a) \cap (M_1 \cup \dots \cup M_{r-1})$.
The marginalization factor of order $r$ of a node $a \in M_r$ generalizes
Eqs.~\eqref{eq:g1} and~\eqref{eq:second-order-term},
\begin{equation}
    g(r, a) = \sum_{z_a = 0}^{1} (-1)^{x_a z_a}
              \left[ \prod_{j=1}^{r-1} \prod_{c \in M_j \cap N(a)} g(j,c) \right] g(0,a) ,
\label{eq:nth-order-term}
\end{equation}
where the product runs over the children of $a$, whose factors are thus
nested inside the factor of $a$. Since every node has at most one parent,
every factor is nested inside at most one other factor. The nodes without
a parent,
\begin{equation}
    M_r' = M_r \setminus N\left( \bigcup_{k > r} M_k \right) ,
    \qquad r = 1, \dots, m ,
    \label{eq:miprime}
\end{equation}
where $M_m' = M_m$, are the only ones
whose factors appear explicitly in the formula of order $m$,
\begin{equation}
    A(\boldsymbol{x}) = \frac{1}{2^{|V|}} \sum_{\boldsymbol{z} \in \{0,1\}^{|R|}}
    (-1)^{\boldsymbol{x} \cdot \boldsymbol{z}}
    \left[ \prod_{r = 1}^{m} \prod_{a \in M_r'} g(r,a) \right] \exp(i\phi_R) ,
\label{eq:formulan}
\end{equation}
with $R = R_m$, which reduces to Eqs.~\eqref{eq:formula1m}
and~\eqref{eq:formula2} for $m = 1, 2$. Fig.~\ref{fig:graphn} illustrates
such a family of sets: each node without a parent (triangles), together with its children, their children, and so on, forms a tree whose factor appears once in Eq.~\eqref{eq:formulan}.

Equation~\eqref{eq:formulan} follows by induction over the number of
marginalized sets. Suppose that it holds for $M_1, \dots, M_r$, which for
$r = 0$ is Eq.~\eqref{eq:amplitude}. Since $M_{r+1}$ is independent,
$\phi_{R_r} = \sum_{a \in M_{r+1}} \psi_a + \phi_{R_{r+1}}$. The bit of a
node $a \in M_{r+1}$ then appears in $(-1)^{x_a z_a}$, in $g(0,a)$, and in
the factors of its children, which by Eq.~\eqref{eq:Mnconstraint} have no
other neighbor in later sets and therefore still appear explicitly. It
appears in no other factor, since a node nested inside an explicit factor
already has a parent and, by Eq.~\eqref{eq:Mnconstraint}, cannot also be
adjacent to $a$. Distinct nodes of $M_{r+1}$ have distinct children, and
$g(0,a)$ contains no other bit of the independent set $M_{r+1}$, so the
sums over the bits of $M_{r+1}$ factorize, each giving the factor $g(r+1,a)$
of Eq.~\eqref{eq:nth-order-term}. This is Eq.~\eqref{eq:formulan} for
$M_1, \dots, M_{r+1}$.

\medskip
\noindent\textbf{Sequential construction of the sets.}
The examples construct the sets one after the other, and this can be
continued to arbitrary order. Given $M_1, \dots, M_{r}$, a node of
$R_{r}$ is a candidate for $M_{r+1}$ if it is not adjacent to an already marginalized node that has a parent, and two candidates cannot both enter $M_{r+1}$ if they
are adjacent or share an already marginalized neighbor without a parent. Choosing $M_{r+1}$ is
therefore again an independent-set problem, on an auxiliary graph of the
candidates in which every such pair is connected. Sets are added until no candidates are left. Note that $M_2$ is never empty as long as $R_1$ is not, since no node has a
parent yet and any single node of $R_1$ is compatible with $M_1$. This is no
longer true for $r \geq 3$: $M_3$ can be empty even if $R_2$ is not, as in a
triangle with $M_1 = \{0\}$ and $M_2 = \{1\}$.

\begin{figure*}[htbp]
\centering
\newcommand{\legendraise}{0.4cm}
\newcommand{\spidercoords}{%
  \coordinate (p0) at (0,0);
  \coordinate (p1) at (90:1.2);  \coordinate (p4) at (90:2.4);
  \coordinate (p2) at (210:1.2); \coordinate (p5) at (210:2.4);
  \coordinate (p3) at (330:1.2); \coordinate (p6) at (330:2.4);}
\subfloat[$M_1$ maximum: $|R_2| = 2$.\label{fig:spider-max}]{%
\begin{tikzpicture}[scale=0.6, transform shape,
    medge/.style={edge, line width=1.2pt}]
  \spidercoords
  \foreach \u/\v in {0/2, 0/3, 2/5, 3/6} \draw[redge] (p\u) -- (p\v);
  \foreach \u/\v in {0/1, 1/4}           \draw[medge] (p\u) -- (p\v);
  \foreach \v in {0,4,5,6} \node[neuron, draw=cMone, fill=cMone!15]     at (p\v) {$\v$};
  \foreach \v in {1}       \node[neuron, draw=cMthree, fill=cMthree!15] at (p\v) {$\v$};
  \foreach \v in {2,3}     \node[neuron, draw=cMtwo, fill=cMtwo!15]     at (p\v) {$\v$};
\end{tikzpicture}%
}%
\hspace{2.5em}%
\subfloat[$M_1$ maximal: $|R_2| = 1$.\label{fig:spider-maximal}]{%
\begin{tikzpicture}[scale=0.6, transform shape,
    medge/.style={edge, line width=1.2pt}]
  \spidercoords
  \foreach \u/\v in {0/1, 0/2, 0/3} \draw[redge] (p\u) -- (p\v);
  \foreach \u/\v in {1/4, 2/5, 3/6} \draw[medge] (p\u) -- (p\v);
  \foreach \v in {1,2,3} \node[neuron, draw=cMone, fill=cMone!15]     at (p\v) {$\v$};
  \foreach \v in {4,5,6} \node[neuron, draw=cMthree, fill=cMthree!15] at (p\v) {$\v$};
  \foreach \v in {0}     \node[neuron, draw=cMtwo, fill=cMtwo!15]     at (p\v) {$\v$};
\end{tikzpicture}%
}%
\hspace{2.5em}%
\subfloat[$M_1$ non-maximal: $|R_3| = 0$.\label{fig:spider-tree}]{%
\begin{tikzpicture}[scale=0.6, transform shape,
    medge/.style={edge, line width=1.2pt}]
  \spidercoords
  \foreach \u/\v in {0/1, 0/2, 0/3, 1/4, 2/5, 3/6} \draw[medge] (p\u) -- (p\v);
  \foreach \v in {4,5,6} \node[neuron, draw=cMone, fill=cMone!15]     at (p\v) {$\v$};
  \foreach \v in {1,2,3} \node[neuron, draw=cMthree, fill=cMthree!15] at (p\v) {$\v$};
  \foreach \v in {0}     \node[neuron, draw=cMm, fill=cMm!15]         at (p\v) {$\v$};
\end{tikzpicture}%
}%
\hspace{2.5em}%
\raisebox{\legendraise}{%
\begin{tikzpicture}[font=\footnotesize,
    lgnode/.style={circle, thick, minimum size=7pt, inner sep=0pt},
    lgtext/.style={anchor=west, inner sep=2pt}]
  \node[lgnode, draw=cMone, fill=cMone!15]     at (0.3, 0)    {};
  \node[lgtext] at (0.45, 0)    {$M_1$};
  \node[lgnode, draw=cMthree, fill=cMthree!15] at (0.3,-0.45) {};
  \node[lgtext] at (0.45,-0.45) {$M_2$};
  \node[lgnode, draw=cMm, fill=cMm!15]         at (0.3,-0.9)  {};
  \node[lgtext] at (0.45,-0.9)  {$M_3$};
  \node[lgnode, draw=cMtwo, fill=cMtwo!15]     at (0.3,-1.35) {};
  \node[lgtext] at (0.45,-1.35) {$R_2$};
\end{tikzpicture}}

\caption{Three choices of the sets $M_1$ (blue), $M_2$ (green) and $M_3$
(amber) on the same graph, with the remaining set (orange). Thick edges
connect marginalized nodes. (a) Choosing $M_1 = \{0, 4, 5, 6\}$, the unique
maximum independent set, forces $M_2$ to contain a single node, since all
remaining nodes are neighbors of node 0, which may have at most one neighbor
in $M_2$. (b) Choosing the smaller, maximal independent set
$M_1 = \{1, 2, 3\}$ allows all three leaves to enter $M_2$, which leaves a
smaller remaining set; node 0 cannot be added as a third set, since nodes 1,
2 and 3 would then have two neighbors in later sets. (c) With the
non-maximal independent set $M_1 = \{4, 5, 6\}$, the compatible sets
$M_2 = \{1, 2, 3\}$ and $M_3 = \{0\}$ leave an empty remaining set
$R_3$.}
\label{fig:example12}
\end{figure*}
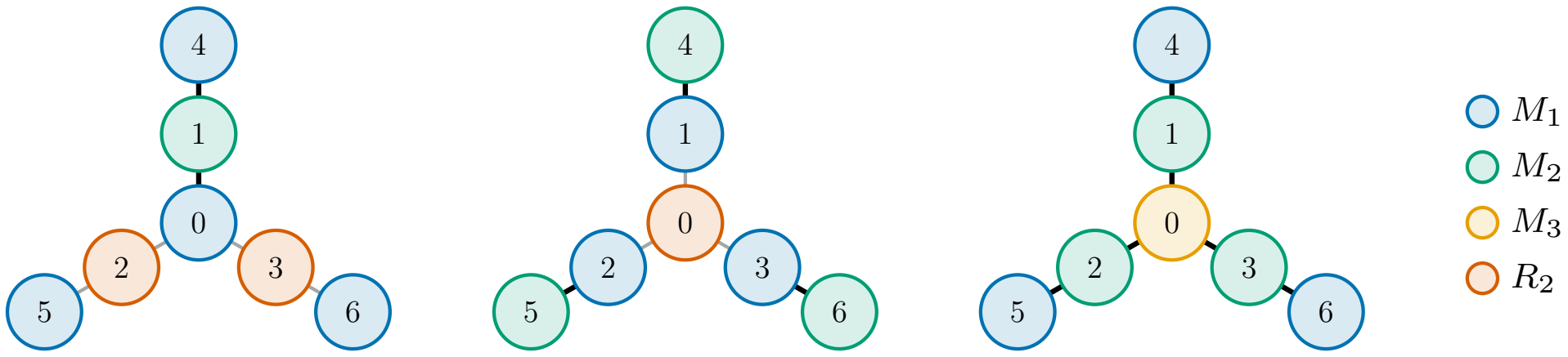

\begin{figure*}[htbp]
\centering
\includegraphics[width=\textwidth]{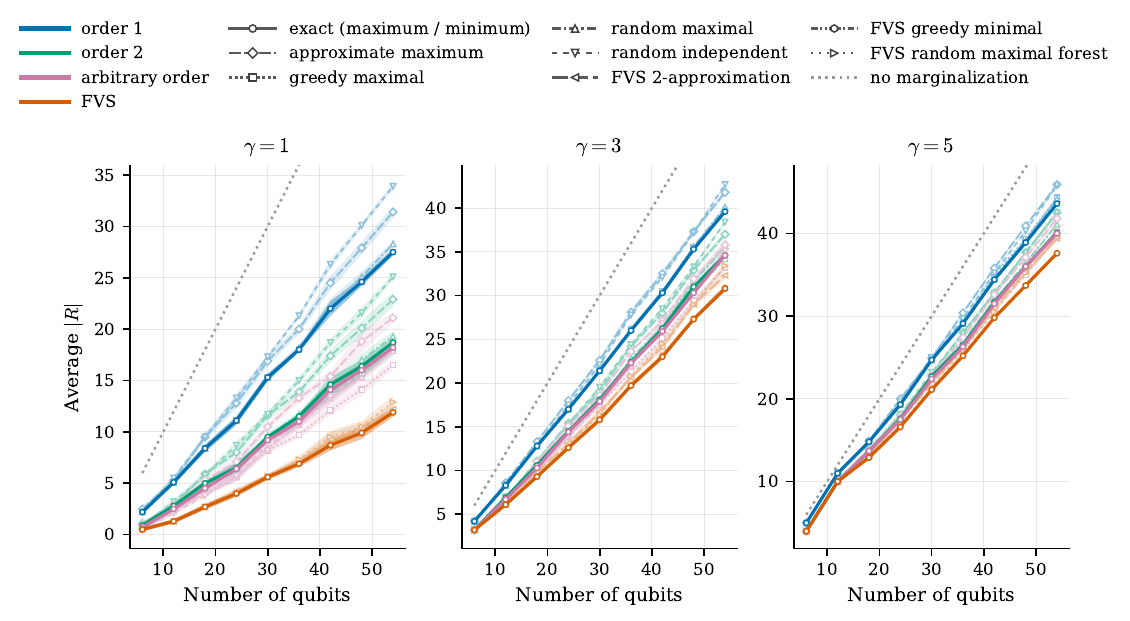}
\caption{Average size of the remaining set $|R|$ for the IQP graph ensembles
of Fig.~\ref{fig:R_main}, with $\gamma = 1, 3, 5$ (from left to right). Colors
give the construction: order 1 (blue), order 2 (green), sequential
construction of arbitrary order (pink), and sets obtained from a feedback
vertex set (orange). Thick lines: exact constructions, computed and proven
optimal with CP-SAT~\cite{cpsatlp}. Thin lines: the heuristics described in
the text, with the same heuristic choosing every set of a sequence and
randomized heuristics repeated $100$ times per circuit, keeping the smallest
$|R|$. The dotted line corresponds to no marginalization. Each point is
averaged over $10$ circuits; shaded regions show one standard error of the
mean, but are barely visible.}
\label{fig:order-n-methods}
\end{figure*}

A sequential construction choosing $M_r$ as maximum independent sets (of
the whole graph for $r=1$ and of the corresponding auxiliary graphs for
$r>1$) does not necessarily minimize $R_r$: for instance, a large $M_1$
leaves more nodes of $M_1$ that may have at most one neighbor in $M_2$,
which can force $M_2$ to be small, as in Fig.~\ref{fig:example12}. Because of
this, and because finding maximum independent sets is hard for a generic
graph, we also consider the following heuristics for the whole family of sets: \emph{greedy maximal} sets, built by repeatedly adding a
node of minimum degree (ties broken at random) and removing its neighbors;
\emph{random maximal} sets, built by adding the nodes in random order as long
as the set remains independent; \emph{random independent} sets, in which
each node is added, in random order, only with probability $1/2$, giving in
general non-maximal sets; and the \emph{approximate maximum} independent
sets of NetworkX~\cite{networkx}, based on
Ref.~\cite{BoppanaHalldorsson1992}. The randomized heuristics are repeated
multiple times and the best candidate is kept. In Fig.~\ref{fig:order-n-methods},
greedy maximal sets perform best among these heuristics, matching or
slightly improving on maximum independent sets depending on the order: by taking nodes of low
degree first, they resemble the leaves of a forest and leave the nodes with
many neighbors, which should become parents in later sets, for later.

\medskip
\noindent\textbf{Admissible sets and forests.}
Equation~\eqref{eq:formulan} is exact for any family of sets that are
independent and satisfy the compatibility condition in Eq.~\eqref{eq:Mnconstraint}, and, as we show
below, its evaluation cost depends only on how many nodes are marginalized in total. This
raises the question of which sets of nodes $M = M_1 \cup \dots \cup M_m$
can be marginalized at all, for some distribution of their nodes over the
sets. The answer is that this is possible if and only if the subgraph
induced by $M$ is a forest. If $M$ contained a cycle, the node of the
cycle in the set of lowest index would have both of its neighbors on the
cycle in later sets, since by independence they cannot lie in the same set,
in contradiction with Eq.~\eqref{eq:Mnconstraint}; the nodes of a cycle can
therefore never all be marginalized in the structured way we present, whichever way they are assigned to the
sets. Conversely, if $M$ is a forest, choose a root in each tree and assign
every node $a$ to $M_{h(a)}$, where $h(a)$ is its height, i.e.\ $h(a) = 1$
for leaves and $h(a) = 1 + \max_{c} h(c)$ over its children $c$ otherwise.
Adjacent nodes are then parent and child, with different heights, and the
only neighbor of a node in a later set is its parent, so both conditions
hold for any choice of roots. The roots form the sets $M_r'$ from Eq.~\eqref{eq:miprime}, and the
remaining set $R$ is a feedback vertex set, whose removal from the graph leaves no
cycles. The formula of first order is the special case of a forest
without edges, i.e.\ an independent set.

In the graph $G^{(1)}$ of Fig.~\ref{fig:graph1},
$M_1 \cup M_2 \cup \{6\}$ induces a forest, so node $6$ becomes admissible after redistributing the
nodes as, for instance,  $M_1 = \{0, 2, 3, 6\}$, $M_2 = \{4, 5\}$, $M_3 = \{1\}$. Three sets
are needed because the path $0-4-1-6$ has height at least three for any
choice of root. Node $7$, instead, lies on the cycle $0-4-7$, and
$R = \{7\}$ is the minimum feedback vertex set of $G^{(1)}$.

The graph of Fig.~\ref{fig:example12} is a tree, so all of its nodes can be
marginalized as in Fig.~\ref{fig:spider-tree}, with $M_1 = \{4,5,6\}$, $M_2 = \{1,2,3\}$, $M_3 = \{0\}$,
and $R = \emptyset$, compared with $|R_2| = 2$ and $|R_2| = 1$ for the two
choices at second order.

\medskip
\noindent\textbf{Direct construction of the sets.}
By this characterization, the sets can be constructed directly from a
feedback vertex set $R$: its complement $V \setminus R$ is a forest, whose
nodes are assigned to the sets according to their height. Any construction
of admissible sets, sequential or direct, yields a forest, whose complement is
a feedback vertex set, so the sets obtained from a minimum feedback vertex
set are at least as good as any other.

Finding a minimum feedback vertex set is NP-hard, but for the graph sizes
considered here, it can be solved to proven optimality with the CP-SAT solver
of OR-Tools~\cite{cpsatlp}. For larger graphs, heuristics can be used
instead. We consider the \emph{2-approximation} of
Ref.~\cite{BeckerGeiger1996}, which guarantees a feedback vertex set at most
twice as large as the minimum (see also Ref.~\cite{Bafna1999}); a
\emph{greedy minimal} construction that repeatedly removes the nodes of
degree at most one, since these cannot lie on a cycle, and adds a node of
maximum degree to $R$; and the complement of a \emph{random maximal forest},
obtained by adding the nodes in random order as long as no cycle is created.
The first two are followed by a pass that returns to the forest every node
of $R$ whose return creates no cycle, so that all three yield minimal
feedback vertex sets. The randomized heuristics are repeated multiple times
and the best candidate is kept.

Figure~\ref{fig:order-n-methods} compares all these constructions. Those
based on feedback vertex sets yield the smallest remaining sets, with the
largest differences for the sparsest graphs, and the greedy feedback vertex
set essentially matches the exact minimum at all densities, so that the
improvement does not require solving the minimum feedback vertex set problem
exactly. As the graphs become denser, all constructions approach each other.

\medskip
\noindent\textbf{Evaluation of the formula.}
Pseudocode~\ref{pseudocode1} computes the amplitude $A(\boldsymbol{x})$ of
Eq.~\eqref{eq:amplitude}, rewritten as Eq.~\eqref{eq:formulan}, with the
sets obtained by the direct construction. Note that this \emph{forest extraction} part could also be done following the sequential approach. The structure of the admissible
sets, in which each node has at most one parent, allows one to evaluate the
formula with a single exponential per marginalized node and bitstring. For
a fixed bitstring $\boldsymbol{z}$ of the remaining set, the factor of a
non-root node $a \in M_r$ depends on the bits of the marginalized nodes only
through the bit of its parent. The algorithm therefore stores, for every
such node and the current $\boldsymbol{z}$, just two values,
$F_0[a] = g(r,a)\bigr|_{z_{p(a)} = 0}$ and
$F_1[a] = g(r,a)\bigr|_{z_{p(a)} = 1}$. Since the parent is the only
neighbor of $a$ in the later sets, the phase $\psi_a|_{z_a=1}$ splits into
$b_a + \sum_{k \in R} w_{ak} z_k$, computed in $\mathit{term}$, and
$w_{ap(a)} z_{p(a)}$, so the two values differ only by the constant phase
factor $\theta_a = \exp(iw_{a,p(a)})$ in the term with $z_a = 1$. The sets
are processed in the order $M_1, M_2, \dots, M_m$, i.e.\ each tree is
traversed from its leaves to its root, so that the values of the children of
a node are available when the node is reached, and the factors of the roots
are multiplied directly into the summand. In this sense, the sets $M_r$ only fix an order in which every node is
processed after its children: the formula and its evaluation could
equivalently be written directly on the rooted forest, with the factor of
each node defined recursively from those of its children.

\begin{algorithm}[H]
\caption{Iterative marginalization algorithm}
\begin{algorithmic}[1]
\Input target bitstring $\boldsymbol{x}$; graph $G = (V,E)$; biases $b$; weights $w$
\Output amplitude $A(\boldsymbol{x})$

\Phase{Forest extraction}
\State $R \gets$ a feedback vertex set of $G$
       \Comment{e.g.\ minimum, or approximate}
\State choose a root in each tree of the forest induced by $V \setminus R$;
       this defines the parent $p(a)$ of every non-root node $a$ and the
       children $\mathrm{ch}(a)$ of every node
\State $h(a) \gets 1$ for leaves, $h(a) \gets 1 + \max_{c \in \mathrm{ch}(a)} h(c)$ otherwise \Comment{height in the trees}
\State $M_r \gets \{a \in V \setminus R : h(a) = r\}$ for
       $r = 1, \dots, m$, with $m = \max_a h(a)$
\For{every non-root node $a \in V \setminus R$}
    \State $\theta_a \gets \exp(iw_{a\,p(a)})$
           \Comment{constant, computed once}
\EndFor

\Phase{Evaluation}
\State $\mathit{amplitude} \gets 0$
\For{$\boldsymbol{z} \in \{0,1\}^{|R|}$}
    \State $\mathit{factor} \gets \exp(i\phi_R)$ \Comment{Eq.~\eqref{eq:phir}}
    \For{$r \gets 1$ to $m$} \Comment{bottom-up: from $M_1$ to $M_m$ as in Fig.~\ref{fig:graphn}}
        \For{$a \in M_r$}
            \Statex \Comment{the children of $a$ lie in $M_1, \dots, M_{r-1}$,
                    so $F_0$ and $F_1$ are already computed for them}
            \State $C_0 \gets \prod_{c \in \mathrm{ch}(a)} F_0[c]$
                   \Comment{factors of the children at $z_a = 0$}
            \State $C_1 \gets \prod_{c \in \mathrm{ch}(a)} F_1[c]$
                   \Comment{factors of the children at $z_a = 1$}
            \State $\mathit{term} \gets (-1)^{x_a}\, C_1
                   \exp\left( i\left(b_a + \sum_{k \in R} w_{ak} z_k \right)\right)$
                   \Comment{term $z_a = 1$}
            \If{$a$ is a root}
                \State $\mathit{factor} \gets \mathit{factor} * (C_0 + \mathit{term})$
                       \Comment{$g(r,a)$}
            \Else
                \State $F_0[a] \gets C_0 + \mathit{term}$
                       \Comment{$g(r,a)$ at $z_{p(a)} = 0$}
                \State $F_1[a] \gets C_0 + \theta_a\, \mathit{term}$
                       \Comment{$g(r,a)$ at $z_{p(a)} = 1$}
            \EndIf
        \EndFor
    \EndFor
    \State $\mathit{amplitude} \gets \mathit{amplitude} + (-1)^{\boldsymbol{x} \cdot \boldsymbol{z}} * \mathit{factor}$
           \Comment{$\boldsymbol{x} \cdot \boldsymbol{z}$ restricted to $R$}
\EndFor
\State \Return $\mathit{amplitude} / 2^{|V|}$
\end{algorithmic}
\label{pseudocode1}
\end{algorithm}

Pseudocode~\ref{pseudocode1} admits several refinements, which could be
explored in future work. The bitstrings of the remaining set can be
enumerated in Gray-code order, so that consecutive bitstrings differ in a
single bit, and only the factors of the nodes adjacent to the flipped bit,
together with their ancestors (the nodes on the path to the root), need to be recomputed. The restricted phase $\phi_R$ must also be updated. The bits of the target bitstring $\boldsymbol{x}$ on the remaining set enter Eq.~\eqref{eq:formulan} only through the sign $(-1)^{\boldsymbol{x}\cdot\boldsymbol{z}}$. This allows amplitudes whose target bitstrings differ only on the remaining set to be computed jointly using a fast Walsh--Hadamard transform, which may be advantageous when many such amplitudes are needed.
Finally, the sum over bitstrings is trivially parallelizable. None of these
refinements changes the exponential scaling $2^{|R|}$ of the cost.

\medskip
\noindent\textbf{Computational cost.}
We use the number of exponential evaluations as a simplified measure of computational cost, excluding one-time preprocessing such as the
constants $\theta_a$ from Pseudocode~\ref{pseudocode1}. This count isolates the reduction achieved by marginalization, although it does not capture the full arithmetic cost. For each of the $2^{|R|}$ bitstrings,
Pseudocode~\ref{pseudocode1} evaluates $\exp(i\phi_R)$ and one exponential
per marginalized node, so that the cost of the formula of order $m$ is
\begin{equation}
    c = 2^{|R|} \bigl( 1 + |M_1| + \dots + |M_m| \bigr)
      = 2^{|R|} \bigl( 1 + |V| - |R| \bigr) ,
    \label{eq:cost-n}
\end{equation}
compared with $2^{|V|}$ for Eq.~\eqref{eq:amplitude}. For the graph
$G^{(1)}$ of the examples, with $|V| = 8$, the cost is $256$ without
marginalization, $2^4 \cdot 5 = 80$ for the formula of first order,
$2^2 \cdot 7 = 28$ for the formula of second order, and $2 \cdot 8 = 16$
with node $6$ included as above. The cost depends only on the size of the
remaining set, and not on how the marginalized nodes are distributed over
the sets. Writing the cost with $K$ marginalized nodes in total as $c_K = 2^{|V|-K}(1+K)$,
marginalizing one more node changes it by the factor
\begin{equation}
    \frac{c_{K+1}}{c_K} = \frac{2^{|V|-K-1} (2 + K)}{2^{|V|-K} (1 + K)}
    = \frac{2 + K}{2 + 2K} ,
    \label{eq:cost-ratio}
\end{equation}
which equals $1$ for $K = 0$, since the first marginalized node doubles the
work per bitstring while halving the number of bitstrings, and is smaller
than $1$ for every $K \geq 1$, approaching $1/2$ for large $K$. The cost
therefore decreases strictly with every further marginalized node beyond the first.

\section{Qubit Removal Without ZX-Calculus} \label{app:sec:qubit_removal_without_ZX_calculus}
An arbitrary amplitude of an IQP circuit output can be written as
\begin{align*}
    A(\boldsymbol{x}) &= \bra{x_1, x_2, \dots, x_n} H^{\otimes n} D H ^ {\otimes n} \ket{\boldsymbol{0}}, \numberthis
\end{align*}
where $x_i \in \{0,1\}$. For any qubit $i$, we have
\begin{align*}
    A(\boldsymbol{x}) &= \bra{x_1, x_2, \dots, x_n} H^{\otimes n} D H ^ {\otimes n} \ket{\boldsymbol{0}} \numberthis \\
    &= \bra{x_1, x_2, \dots, x_n} H^{\otimes n} D \ket{\boldsymbol{+}} \numberthis \\
    &= \frac{1}{\sqrt{2}}\bra{x_1, x_2, \dots, x_n} H^{\otimes n} D \ket{+} ^ {\otimes i-1} \ket{0} \ket{+} ^ {\otimes n-i} + \frac{1}{\sqrt{2}}\bra{x_1, x_2, \dots, x_n} H^{\otimes n} D \ket{+} ^ {\otimes i-1} \ket{1} \ket{+} ^ {\otimes n-i} \numberthis \label{eq:target_amplitude}
\end{align*}
Let us investigate each summand in more detail
\begin{align*} \label{eq:summand}
    &\frac{1}{\sqrt{2}}\bra{x_1, x_2, \dots, x_n} H^{\otimes n} D \ket{+} ^ {\otimes i-1} \ket{j} \ket{+} ^ {\otimes n-i} = \frac{1}{\sqrt{2}}\bra{x_1,  \dots, x_n} H^{\otimes n} D^{(1)}  D^ {(2)} \ket{+} ^ {\otimes i-1} \ket{j} \ket{+} ^ {\otimes n-i}, \numberthis
\end{align*}
where $D^{(1)}$ consists of all the single qubit diagonal gates, $D^{(2)}$ consists of all the two-qubit diagonal gates, and $j \in \{0,1\}$.

Let $D^{(1)} = \prod \limits_{p=1}^n {R_Z}_p(b_p), D^{(2)} = \prod \limits_{p,q=1, p<q}^n CP_{pq}(w_{pq}) $, where ${R_Z}_p(\theta) $ is the single qubit $R_Z$ gate applied on qubit $p$ with angle $\theta$ and $ CP_{pq}(\theta)$ is the controlled-phase gate applied on qubits $p,q$ with angle $\theta$.

Now, we recall a result from Ref.~\cite{rajakumar2024polynomial}, which we already mentioned in Sec.~\ref{sec:probcomp}:
\begin{lemma}[\cite{rajakumar2024polynomial}]
\label{le:rajakumar}
    Let $CP$ be a controlled-phase gate and $R_Z$ a phase gate as defined in Sec.~\ref{subsec:iqp}. Then we have
    \begin{equation}
        CP(\theta) \ket{j} \ket{\psi} = \ket{j} R_Z(j\theta) \ket{\psi},
    \end{equation}
    for any rotation angle $\theta$, single-qubit state $\ket{\psi}$ and $j \in \{ 0,1\}$.
\end{lemma}

According to this lemma, since all gates within $D^{(2)}$ are controlled-phase gates, all of them that were being applied to qubit $i$ will reduce to single-qubit rotations. This means that when we view the IQP circuit as a graph, then we can write the amplitude as a linear combination of two IQP circuit amplitudes, each having an interaction graph with node (qubit) $i$ and all its incident edges (controlled-phase gates) removed. Then Eq.~\eqref{eq:summand} becomes
\begin{align*}
    &\frac{1}{\sqrt{2}}\bra{x_1,  \dots, x_n} H^{\otimes n} D^{(1)}  D^ {(2)} \ket{+} ^ {\otimes i-1} \ket{j} \ket{+} ^ {\otimes n-i} \\
    = &\frac{1}{\sqrt{2}}\bra{x_1,  \dots, x_{i-1} x_{i+1} \dots x_n} H^{\otimes n-1} D^{(1,i)}  D^ {(2,i)} \left[ \prod \limits_{p=1, p \neq i}^{n} {R_Z}_p(jw_{ip}) \right] \ket{+} ^ {\otimes n-1}  \bra{x_i} H R_Z(jb_{i}) \ket{j}  \numberthis,
\end{align*}
where $D^{(1,i)} = \prod \limits_{p=1, p \neq i}^n {R_Z}_p(b_p)$, $D^{(2,i)} = \prod \limits_{p,q=1, p < q, p\neq i, q \neq i}^n CP_{pq}(w_{pq}) $. Plugging this back into Eq.~\eqref{eq:target_amplitude} means that we are now able to write the target $n$-qubit amplitude as a linear combination of two $(n-1)$-qubit amplitudes. Removing $n-l$ nodes can be seen as repeating this procedure on the individual summands, and this will yield $2^{n-l}$ $l$-qubit amplitudes.

\section{Algorithm to Estimate Collision Probability} \label{app:sec:algorithm_to_estimate_collision_probability}

Let $U= H^{\otimes n} D H^{\otimes n}$, where $D$ is a diagonal unitary. Then we have
\begin{align}
    \mu &= \sum \limits_{\boldsymbol{x} \in \{ 0,1\}^n} \left( \bra{\boldsymbol{x}} H^{\otimes n} D H^{\otimes n} \ket{\boldsymbol{0}} \bra{\boldsymbol{0}} H^{\otimes n} D^{\dag} H^{\otimes n} \ket{\boldsymbol{x}} \right) ^ 2 \\
    &= \sum \limits_{\boldsymbol{x} \in \{ 0,1\}^n}\text{tr} \left( H^{\otimes n} \ket{\boldsymbol{x}} \bra{\boldsymbol{x}} H^{\otimes n} D H^{\otimes n} \ket{\boldsymbol{0}} \bra{\boldsymbol{0}} H^{\otimes n} D^{\dag}  \right) ^ 2   \\
    &= \sum \limits_{\boldsymbol{x} \in \{ 0,1\}^n}\text{tr} \left( H^{\otimes n} \ket{\boldsymbol{x}} \bra{\boldsymbol{x}} H^{\otimes n} D H^{\otimes n} \ket{\boldsymbol{0}} \bra{\boldsymbol{0}} H^{\otimes n} D^{\dag}  \otimes H^{\otimes n} \ket{\boldsymbol{x}} \bra{\boldsymbol{x}} H^{\otimes n} D H^{\otimes n} \ket{\boldsymbol{0}} \bra{\boldsymbol{0}} H^{\otimes n} D^{\dag} \right) \\
    &= \sum \limits_{\boldsymbol{x} \in \{ 0,1\}^n}\text{tr} \left( \left( H^{\otimes n} \ket{\boldsymbol{x}} \bra{\boldsymbol{x}} H^{\otimes n} \otimes H^{\otimes n} \ket{\boldsymbol{x}} \bra{\boldsymbol{x}} H^{\otimes n} \right) \left( D H^{\otimes n} \ket{\boldsymbol{0}} \bra{\boldsymbol{0}} H^{\otimes n} D^{\dag} \otimes D H^{\otimes n} \ket{\boldsymbol{0}} \bra{\boldsymbol{0}} H^{\otimes n} D^{\dag} \right) \right) \\
    &= \text{tr}\left( A B \right)\\
    &= \sum \limits_{i,j=0}^{2^n-1} \frac{A_{ij}^2}{\| A\|_F^2} \cdot \frac{B_{ij}\| A\|_F^2}{A_{ij}} \,
\end{align}
where
\begin{align}
    A &\coloneqq \sum \limits_{\boldsymbol{x} \in \{ 0,1\}^n} H^{\otimes n} \ket{\boldsymbol{x}} \bra{\boldsymbol{x}} H^{\otimes n} \otimes H^{\otimes n} \ket{\boldsymbol{x}} \bra{\boldsymbol{x}} H ^{\otimes n} \\
    B &\coloneqq DH \ket{\boldsymbol{0}} \bra{\boldsymbol{0}} H D^{\dagger} \otimes DH \ket{\boldsymbol{0}} \bra{\boldsymbol{0}} H D^{\dagger}.
\end{align}
$\mu$ is simply the expectation of a random variable that assumes the value $\frac{B_{ij}\| A\|_F^2}{A_{ij}}$ with probability $ \frac{A_{ij}^2}{\| A\|_F^2}$. Using Hoeffding's inequality, we know that the sample complexity to get an $\epsilon$ additive approximation scales as $\mathcal{O}(\max \limits_{i,j} \left| \frac{B_{ij}\| A\|_F^2}{A_{ij}} \right|^2 /\epsilon^2)$.

Next, we prove that $\max \limits_{i,j} \left| \frac{B_{ij}\| A\|_F^2}{A_{ij}} \right| =1 $, when $ A_{ij}$ is non zero. We do not have to prove the case when  $A_{ij} = 0$ since that event has probability $0$.

Notice that
\begin{align}
    \|A\|_F^2 &= \text{tr} \left( A^{\dag} A\right) \\
    &= \text{tr} \left( \sum \limits_{\boldsymbol{x},\boldsymbol{y} \in \{ 0,1\}^n} \left( H^{\otimes n} \ket{\boldsymbol{x}} \bra{\boldsymbol{x}} H^{\otimes n} \otimes H^{\otimes n} \ket{\boldsymbol{x}} \bra{\boldsymbol{x}} H ^{\otimes n} \right) \left(  H^{\otimes n} \ket{\boldsymbol{y}} \bra{\boldsymbol{y}} H^{\otimes n} \otimes H^{\otimes n} \ket{\boldsymbol{y}} \bra{\boldsymbol{y}} H ^{\otimes n} \right) \right) \\
    &= \text{tr} \left( \sum \limits_{\boldsymbol{x},\boldsymbol{y} \in \{ 0,1\}^n} \ket{\boldsymbol{x}} \bra{\boldsymbol{x}} \ket{\boldsymbol{y}} \bra{\boldsymbol{y}} \otimes \ket{\boldsymbol{x}} \bra{\boldsymbol{x}} \ket{\boldsymbol{y}} \bra{\boldsymbol{y}} \right)\\
    &= 2^n.
\end{align}
Also, $| B_{ij}| = \frac{1}{2^{2n}} \ \forall \ i,j$. To understand what $A_{ij}$ is, it helps to look at the vectorized version of $A$. This is simply the vector
\begin{align}
    \ket{A} \coloneqq \sum \limits_{\boldsymbol{x} \in \{ 0,1\}^n} H^{\otimes n} \ket{\boldsymbol{x}} \otimes H^{\otimes n} \ket{\boldsymbol{x}} \otimes H^{\otimes n} \ket{\boldsymbol{x}} \otimes H^{\otimes n} \ket{\boldsymbol{x}}
\end{align}
Let $\ket{A'}$ be a state prepared on four $n$-qubit registers, where we start with all qubits in $\ket{0}$ and do the following:
\begin{enumerate}
    \item Apply $H$ on all $n$ qubits of the first register.
    \item For each qubit $i$ in the first register, apply 3 CNOT gates with the control as this qubit and the targets being the $i^{\text{th}}$ qubit in the second register, third register and fourth register, respectively.
    \item Apply $H$ on all $4n$ qubits.
\end{enumerate}
Then we have $ \sqrt{2^n}\ket{A'} = \ket{A}$. Notice that if we permute the qubits of $\ket{A'}$, we will get a state of the form $ \ket{A''} ^ {\otimes n}$, where
\begin{align}
    \ket{A''} = H^{\otimes 4}\frac{1}{\sqrt{2}} \left( \ket{0000} + \ket{1111}\right)
\end{align}
Each entry of $\ket{A''}$ is either $0$ or $\frac{1}{2\sqrt{2}}$. Hence, $A_{ij}$ is either $0$ or $\frac{1}{2^n}$. Hence,
$\max \limits_{i,j} \left| \frac{B_{ij}\| A\|_F^2}{A_{ij}} \right| = 1$ if $ A_{ij} $ is non-zero.

Note that any $B_{ij}$ can be computed using cost scaling as $\mathcal{O}(\text{poly}(n))$. Given the separable (up to a known permutation of qubits) nature of $\ket{A}$, sampling from its normalized version (which is equivalent to sampling from $\frac{A_{ij}^2}{\| A\|_F^2}$ up to a known permutation) is also efficient.

\section{Algorithm to Estimate Pauli Expectations of IQP Circuit Outputs}
\label{app:sec:pauli}

Let $P = P^{(1)} \otimes P^{(2)} \otimes \dots \otimes P^{(n)}$, with $d$ of the $P^{(k)}$s being $\mathds1$, and the rest being either Pauli observables $ X, Y $ or $Z$. Then, the expectation of $P$ with the output state of an IQP circuit $ U=H^{\otimes n} D H^{\otimes n}$ is
\begin{align}
    \bra{\boldsymbol{0}} U^{\dagger} P U \ket{\boldsymbol{0}}
    &= \text{tr} \left( P U\ket{\boldsymbol{0}}\bra{\boldsymbol{0}} U^{\dagger}\right) \\
    &= \text{tr} \left( P H^{\otimes n} D H^{\otimes n} \ket{\boldsymbol{0}}\bra{\boldsymbol{0}} H^{\otimes n} D^{\dagger} H^{\otimes n}\right) \\
    &= \text{tr} \left( H^{\otimes n} P H^{\otimes n} D H^{\otimes n} \ket{\boldsymbol{0}}\bra{\boldsymbol{0}} H^{\otimes n} D^{\dagger} \right) \\
    &= \sum \limits_{i,j=0}^{2^n-1} A_{ij} B_{ij} \\
    &= \sum \limits_{i,j=0}^{2^n-1} \frac{|A_{ij}|^2}{\| A\|_F^2} \cdot \frac{B_{ij}\| A\|_F^2}{\overline{A_{ij}}}
\end{align}
where $A = H^{\otimes n} \overline{P} H^{\otimes n}$ and $B = D H^{\otimes n} \ket{\boldsymbol{0}}\bra{\boldsymbol{0}} H^{\otimes n} D^{\dagger}$. Note that $A$ is also a separable observable, and $\|A\|_F^2 = 2^n$.

Similar to the calculations in Appendices~\ref{app:sec:algorithm_to_estimate_collision_probability} and~\ref{app:sec:marginal_probability}, $ \bra{\boldsymbol{0}} U^{\dagger} P U \ket{\boldsymbol{0}}$ is simply the expectation of a random variable that assumes the value $\frac{B_{ij}\| A\|_F^2}{A_{ij}}$ with probability $ \frac{| A_{ij} |^2}{\| A\|_F^2}$. Using Hoeffding's inequality, we know that the sample complexity to get an $\epsilon$ additive approximation scales as $\mathcal{O}(\max \limits_{i,j} \left| \frac{B_{ij}\| A\|_F^2}{A_{ij}} \right|^2 /\epsilon^2)$.

Arguments regarding the classical computational efficiency are very similar to those in Appendix~\ref{app:sec:marginal_probability}. Note that $A$ is a product matrix, with $\| A\|_F^2 = 2^n$. This means that sampling from the distribution $\frac{|A_{ij}|^2}{\| A\|_F^2}$ is classically efficient. $B_{ij} = \bra{\boldsymbol{i}} D H^{\otimes n} \ket{\boldsymbol{0}}\bra{\boldsymbol{0}} H^{\otimes n} D^{\dagger} \ket{\boldsymbol{j}}$ is simply a product of two IQP circuit phase computations, which are also classically efficient to calculate. This ultimately implies that generating samples from the distribution as well as computing the value that the random variable assumes are both classically efficient. Now, we have to prove that the total number of samples required is independent of $n$, for which we prove that $\max \limits_{i,j} \left | \frac{B_{ij}\| A\|_F^2}{A_{ij}} \right| = 1$.

The value that the random variable assumes has the form
\begin{align}
    \frac{B_{ij}}{A_{ij}} \| A\|_F^2 &= \frac{D_i \overline{D_j}}{2^n} \cdot \frac{2^n}{A_{ij}},
\end{align}
where $D_i, D_j$ are the $i^{\text{th}}$ and $j^{\text{th}}$ diagonal entries of $D$. Notice that $|A_{ij}| = 1$, whenever $|A_{ij}|^2>0$, since it is a product of the form $\prod \limits_{k=1}^n (HP^{(k)}H)_{i_kj_k}$, and $ HP^{(k)}H$ can only be one of $\{ \mathds1, X, Y ,Z\} $. Hence, $\max \limits_{i,j} \left| \frac{B_{ij}\| A\|_F^2}{A_{ij}} \right| = 1$.

\section{Algorithm to Estimate Marginal Probabilities of IQP Circuit Outputs (Poly-box for IQP)} \label{app:sec:marginal_probability}

Let $M = M^{(1)} \otimes M^{(2)} \otimes \dots \otimes M^{(n)}$, with $d$ of the $M^{(k)}$s being $\mathds1$, and the rest being either $ \ket{0}\bra{0} $ or $ \ket{1}\bra{1}$. Then, the marginal probability, $\text{Prob}(M)$, associated with $M$ for an IQP circuit $U=H^{\otimes n} D H^{\otimes n}$ is
\begin{align}
    \text{Prob}(M) &= \bra{\boldsymbol{0}} U^{\dagger} M U \ket{\boldsymbol{0}} \\
    &= \text{tr} \left( M U\ket{\boldsymbol{0}}\bra{\boldsymbol{0}} U^{\dagger}\right) \\
    &= \text{tr} \left( M H^{\otimes n} D H^{\otimes n} \ket{\boldsymbol{0}}\bra{\boldsymbol{0}} H^{\otimes n} D^{\dagger} H^{\otimes n}\right) \\
    &= \text{tr} \left( H^{\otimes n} M H^{\otimes n} D H^{\otimes n} \ket{\boldsymbol{0}}\bra{\boldsymbol{0}} H^{\otimes n} D^{\dagger} \right) \\
    &= \sum \limits_{i,j=0}^{2^n-1} A_{ij} B_{ij} \\
    &= \sum \limits_{i,j=0}^{2^n-1} \frac{A_{ij}^2}{\| A\|_F^2} \cdot \frac{B_{ij}\| A\|_F^2}{A_{ij}}
\end{align}
where $A = H^{\otimes n} M H^{\otimes n}$ and $B = D H^{\otimes n} \ket{\boldsymbol{0}}\bra{\boldsymbol{0}} H^{\otimes n} D^{\dagger}$.

Similar to the calculations in Appendix~\ref{app:sec:algorithm_to_estimate_collision_probability}, $ \text{Prob}(M)$ is simply the expectation of a random variable that assumes the value $\frac{B_{ij}\| A\|_F^2}{A_{ij}}$ with probability $ \frac{A_{ij}^2}{\| A\|_F^2}$. Using Hoeffding's inequality, we know that the sample complexity to get an $\epsilon$ additive approximation scales as $\mathcal{O}(\max \limits_{i,j} \left| \frac{B_{ij}\| A\|_F^2}{A_{ij}} \right|^2 /\epsilon^2)$.

Note that $A$ is a product matrix, with $\| A\|_F^2 = 2^d$. This means that sampling
from the distribution $\frac{A_{ij}^2}{\| A\|_F^2}$ is classically efficient. $B_{ij}
= \bra{\boldsymbol{i}} D H^{\otimes n} \ket{\boldsymbol{0}}\bra{\boldsymbol{0}} H^{\otimes
n} D^{\dagger} \ket{\boldsymbol{j}}$ is simply a product of two IQP circuit phase
computations, which are also classically efficient to calculate. This ultimately implies
that generating samples from the distribution as well as computing the value that
the random variable assumes are both classically efficient. Now, we have to prove
that the total number of samples required is independent of $n$, for which we prove
that $\max \limits_{i,j} \left | \frac{B_{ij}\| A\|_F^2}{A_{ij}} \right| = 1$.

The value that the random variable assumes has the form
\begin{align}
    \frac{B_{ij}}{A_{ij}} \| A\|_F^2 &= \frac{D_i \overline{D_j}}{2^n} \cdot \frac{2^d}{A_{ij}},
\end{align}
where $D_i, D_j$ are the $i^{\text{th}}$ and $j^{\text{th}}$ diagonal entries of $D$. Notice that $|A_{ij}| = \frac{1}{2^{n-d}}$, since it is a product of the form $\prod \limits_{k=1}^n (HM^{(k)}H)_{i_kj_k}$, and since $d$ of the $M^{(k)}$s were $\mathds1$, they will contribute $1$ to the product while the rest will contribute $1/2$ to the product. Hence, $\max \limits_{i,j} \left| \frac{B_{ij}\| A\|_F^2}{A_{ij}} \right| = 1$.

\section{Implementation of the Tensor-Network-Based IQP Amplitude Computation}
\label{app:implementation}

\minititle{Core Algorithm}

\begin{figure}
    \centering
    \begin{minipage}[c]{0.6\textwidth}
        \centering
        \subfloat[interaction graph of an IQP circuits partitioned into kept and removed
        nodes\label{fig:compAmpGraph}]{%
            \includegraphics{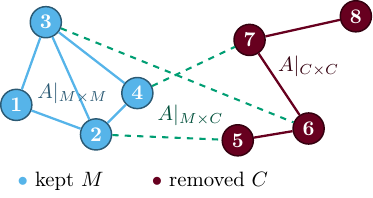}
        }\\[1ex]
        \subfloat[the batched computation of $x$ and $z$ dependable phase entries
        used to compute one $e^{i \Phi(x,z)}C(x,z)$ term (column and row indices are
        reordered for visual clarity)\label{fig:compAmpMtrx}]{%
            \includegraphics{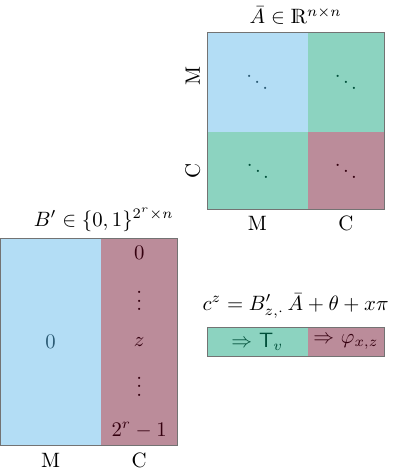}
        }
    \end{minipage}
    \hfill
    \begin{minipage}[c]{0.39\textwidth}
        \centering
        \subfloat[The computation of $a(x)$ as a linear combination of reduced subproblems
        composed of a simpler tensor network of kept qubits $C(x,z)$ and a global
        phase $\varphi_{x,z}$ obtained from the removed qubits.\label{fig:compAmpTNs}]{%
            \includegraphics{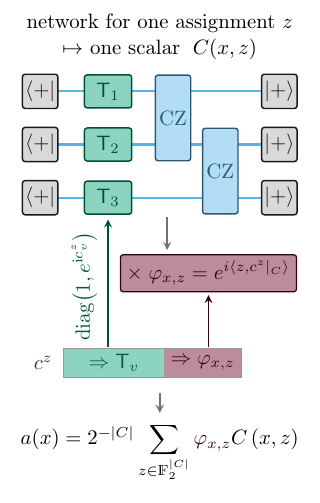}
        }
    \end{minipage}
    \caption{%
    The key phases of the amplitude computation as shown in Pseudocode~\ref{alg:tnAmp}
    are (a) qubit removal, this partitions the interaction graph edges into three
    sets: the set of kept edges $\restr{A}{M \times M}$, the set of removed edges
    $\restr{A}{C \times C}$ and the set of edges $\restr{A}{M \times C}$ connecting
    the graph partitions $M$ and $C$. Then all per values dependent the bitstring
    $x$ and the assignment $z$ of removed nodes get batch computed for all $z \in
    \mathds{F}_2^{|C|}$ and stored in $c^z$. $B'$ enumerates over all $z$ and $\bar{A}$
    the adjacency matrix of the interaction graph with double entries of $\restr{A}{C
    \times C}$ removed. Finally in (c), the tensor network of the kept qubits gets
    updated with the previously (b) computed values $\restr{c^z}{M}$ its contraction
    gets multiplied by $e^{i \langle z , \restr{c^z}{C}\rangle}$.
    }
    \label{fig:compAmp}
\end{figure}

\begin{algorithm}[H]
\caption{Compute Amplitude}
\begin{algorithmic}[1]
\Function{\texttt{computeAmplitude}\ }{$n, x$}
  \State $M \leftarrow$ kept set, $C \leftarrow$ removed set
  \State $A \leftarrow \textsc{couplings}(n, \text{circuit})$
  \State $\bar{A} \leftarrow \textsc{removeVertices}(A, C)$
  \Comment{one triangle of $\restr{A}{C \times C}$ zeroed}
  \State $B \leftarrow \textsc{binaryEnum}(2^{|C|})$
  \Comment{$2^{|C|} \times |C|$, rows enumerate $z \in \mathds{F}_2^{|C|}$}
  \State $B' \leftarrow \textsc{embed}(B)$
  \Comment{$2^{|C|} \times n$, $z$-bits placed at $C$ positions, zero elsewhere}
  \Phase{per-assignment biases and phases:}
  \For{$z \in \mathds{F}_2^{|C|}$}
      \State $c^z \leftarrow B'_{z,\cdot} \bar{A} + \theta + x \pi$
      \Comment{output bits folded in as $x\pi$}
      \State $\Phi(x,z) \leftarrow \bigl\langle z, \restr{c^z}{C}\bigr\rangle$
      \Comment{removed-set phase}
      \State $\varphi_{x,z} \leftarrow e^{i \Phi(x,z)}$
      \State $\textsc{tnUpdate}\bigl(z, \restr{c^z}{M}\bigr)$
      \Comment{biases of the kept qubits}
  \EndFor
  \Phase{batch the TN and contract (parallel):}
  \State $(S,W) \leftarrow \textsc{batchSplit}(2^{|C|})$
  \Comment{$S$ slices of width $W$}
  \For{$s = 0,\dots,S-1$}
    \State $\mathcal{T}_{s} \leftarrow \textsc{tnSlice}\bigl(s, W\bigr)$
  \EndFor
  \State $\{C(x,z)\}_z \leftarrow \textsc{pool.map}\bigl(\textsc{contract},\; \{\mathcal{T}_{s}\}_{s}\bigr)$
  \Comment{kept-set amplitudes $C(x,z)$}
  \State \Return\;
       $\displaystyle \frac{1}{2^{|C|}}
        \sum_{z \in \mathds{F}_2^{|C|}} \varphi_{x,z}\, C(x,z)$
\EndFunction
\end{algorithmic}
\label{alg:tnAmp}
\end{algorithm}

We are interested in computing an IQP amplitude $a(x) = \braket{x | H^{\otimes n}D
| +}$. First we note that $\bra{j \in \mathds{F}_2} H = \bra{+} \RZ(j \pi)$, which
expands to $\bra{x \in \mathds{F}_2^n} H^{\otimes n} = \bra{+} \bigotimes_{i=1}^n \RZ(x_i \pi)$. 
Therefore, we can rewrite the amplitude as $a(x) = \braket{+ | \bigotimes_{i=1}^n \RZ(x_i \pi) D | +}$.
The diagonal $D$ is a product of one qubit $RZ$ rotations and two qubit $CP$ controlled
phase gates. As these gates commute we can factor $D = D_1 D_2$ with $D_1$ containing
all $RZ$ rotations and $D_2$ all $CP$. Then, we can absorb the Hadamard phases into
$D_1$, which leave us with
\begin{equation}
\label{eq:iqpAmp}
    a(x) = \Braket{+ | \bigotimes_{i=1}^n \RZ(x_i \pi + \theta_i) D_2 | +}
\end{equation}
where $\theta_i \in \mathds{R}$ are the rotation angles of the $RZ$ rotations in $D_1$.
The rest of this section is devoted to the computation of Eq.~\eqref{eq:iqpAmp}.

Our algorithm removes qubits from the interaction graph of the complete IQP circuit
to end up with a more favorable graph topology for tensor network contractions. As
described in Appendix~\ref{app:sec:qubit_removal_without_ZX_calculus} the $n$-qubit
amplitude $a(x)$ (Eq.~\eqref{eq:iqpAmp}) can be split into a linear combination
of two $(n-1)$-qubit amplitudes by \emph{removing} an arbitrary qubit $x_i$: 
\begin{equation}
    a(x) = \sum_{j \in \mathds{F}_2} \frac{1}{\sqrt{2}} 
           \Braket{+ | \bigotimes_{p \neq i} \RZ(x_p \pi + \theta_p) D_2 \bigotimes_{p \neq i} \RZ(z_i \theta_{i,p}) | +} 
           \Braket{+ |\RZ(x_i \pi) \RZ(z_i \theta_i) | z_i}
\end{equation}
The second braket term evaluates to $\sqrt{2}^{-1} e^{i \Phi(x_i, z_i)}$ with $\Phi(x_i,
z_i) = z_i(x_i \pi + \theta_i)$. The first braket term can be brought into the form of Eq.~\eqref{eq:iqpAmp} by absorbing both tensor products into one $\bigotimes_{p \neq i}
\RZ(x_p \pi + \theta_p + z_i \theta_{i,p})$, we write: $C(x',z_i) = \braket{+ | \bigotimes_{p \neq i} \RZ(x_p
\pi + \theta_p + z_i \theta_{i,p}) D_2 | +}$, arriving at 
\begin{equation}
\label{eq:ampOneSplit}
a(x) = 2^{-1} \sum_{z_i \in\mathds{F}_2} e^{i \Phi(x_i, z_i)} C(x', z_i) .
\end{equation}
Here, $\{C(x',z_i)\}_{z_i \in \mathds{F}_2}$ will be evaluated through tensor contraction again. 
We will now show how to extend Eq.~\eqref{eq:ampOneSplit} to general form for removing
multiple qubits to further simplify the tensor contractions.

Let $A$ be the adjacency matrix of the IQP interaction graph, where the edges are
labeled by the angles of $CP$ gates in the circuit: $A_{u,v} = \theta_{u,v}$. Then,
we partition the graph into two sets of qubits. Let $M$ be the set of kept qubits such that
$C = [1,n] \setminus M$ is the set of removed qubits. This gives us three classes
of edges: $\restr{A}{M \times M}$ the set of kept edges, $\restr{A}{C \times C}$ the
set of removed edges and $\restr{A}{M \times C}$ the set of edges that cross the graph
partition. To little surprise $\restr{A}{C \times C}$ will end up in $\Phi(x,z)$ and
$\restr{A}{M \times M}$ in $C(x, z)$, when one generalizes Eq.~\eqref{eq:ampOneSplit}
to an arbitrary set of removed qubits. The partition crossing edges need special treatment.
As one can already see for the case of one removed qubit, they will be pulled into
$C(x, z)$ as a bias of their kept-side qubit. See Fig.~\ref{fig:compAmpGraph}
for a depiction of the partitioning of $A$.

For a given assignment $z \in \mathds{F}_2^{|C|}$ of removed qubits we have $C(x,z)
= \braket{+ | \bigotimes_{p \in M} \RZ(x_p \pi + \theta_p + \sum_{v \in C} z_v \theta_{v,p})
D_2 | +}$. For each kept qubit $p \in M$ we absorb biases from three sources into
one $RZ$. First the Hadamard gate induced bias $x_p \pi$ followed by the angle $\theta_p$
which stems from the original $RZ(\theta_p)$ in the IQP circuit. Lastly and presumably
the most interesting bias is $\sum_{v \in C} z_v \theta_{v,p}$ which are exactly the
contributions to $p$ by its edges in $\restr{A}{M \times C}$. 

Now, let us generalize $\Phi(x, z)$. First we note that $\prod_{z_i \in z} \sqrt{2}^{-1}
e^{i \Phi(x_i, z_i)} = \sqrt{2}^{-|z|} e^{i \sum_{z_i} \Phi(x_i, z_i)}$. Consider
an edge $(u,v) \in \restr{A}{M \times C}$, its $CP$ angle contributes to the bias
of $u$ in $C(x,z)$. If we now also remove $v$ from $M$, the edge moves from $\restr{A}{M
\times C}$ to $\restr{A}{C \times C}$, its angle does no longer appear in $C(\cdot,
\cdot)$. In fact, all edges $(u,v) \in \restr{A}{C \times C}$ contribute a term $z_u
z_v \theta_{u,v}$ to the generalized $\Phi(x,z) = \sum_{z_i \in z} z_i (x_i \pi +
\theta_i) + \sum_{(u,v) \in \restr{A}{C \times C}} z_u z_v \theta_{u,v}$ or alternatively
$\Phi(x,z) = \sum_{z_i \in z} z_i \left(x_i \pi + \theta_i + \sum_{(z_i,v) \in \restr{A}{C
\times C}} z_v\theta_{z_i,v}\right)$. We conclude with the generalized form 
\begin{equation}
    \label{eq:ampLinComb}
    a(x) = \frac{1}{2^{|C|}} \sum_{z \in \mathds{F}_2^{|C|}} e^{i \Phi(x, z)} C(x, z) ,
\end{equation}
with $\Phi(x,z)$ and $C(x, z)$ as described above. Note that in $C(x,z)$ the $D_2$
network of $CP$ gates is independent of $x$ and $z$. The only part that needs to be
updated for every $x$ and $z$ are the $|M|$ many bias tensors $T_p(x,z) = \RZ(x_p \pi +
\theta_p + \sum_{v \in C} z_v \theta_{v,p})$.

Both, $\Phi(x, z)$ and $\{T_p(x, z)\}_{p \in M}$ can be batch computed. We start by
creating a binary matrix $B \in \mathds{F}_2^{2^{|C|} \times |C|}$ enumerating all
$2^{|C|}$ assignments of $z \in \mathds{F}_2^C$, such that each row in $B$ corresponds
to an assignment: $B_{z,\cdot} = z$. Then, we embed $B$ into a matrix $B' \in \mathds{F}_2^{2^{|C|}
\times n}$ by placing each column $B_{\cdot,z_i}$ at the column in $B$ that corresponds
to the qubit $z_i$ is assigned to and sets any other columns in $B$ to $0$. Now, create
an altered adjacency matrix $\bar{A}$ that zeros one of the two symmetric entries
$(u,v)$, $(v,u)$ of every edge in $\restr{A}{C \times C}$; this removes doubled entries and prohibits double counting of $\theta_{u,v}$
angles in $\Phi(x, z)$ later on. The product $B'\bar{A}$ collects all angles $\theta_{u,v}$
of edges $(u,v) \cap C \neq \emptyset$ touching removed qubits. For a specific assignment
$z$ of the removed qubits we get the corresponding contributions looking at the row $B'_{z,\cdot}\bar{A}$.
We can filter for the edge class $\restr{A}{M \times C}$ by restricting $\restr{B'\bar{A}}{M}$
and similarly for $\restr{A}{C \times C}$ by $\restr{B'\bar{A}}{C}$. Again, for a
specific assignment $z$ that translates to $\restr{B'_{z,p}\bar{A}}{M} = \sum_{v \in
C} z_v \theta_{v,p})$ for $p \in M$ and $\restr{B'_{z,i}\bar{A}}{C} = \sum_{(z_i,v)
\in \restr{A}{C \times C}} z_v \theta_{z_i, v}$. In a final step we create a vector
$c^z = B'_{z,\cdot}\bar{A} + \theta + x \pi$ for each assignment and get: $\Phi(x,z)
= \left\langle z, \restr{c^z}{C}\right\rangle$ and $T_b = \RZ(c^z_b)$. Figure~\ref{fig:compAmpMtrx}
shows a schematic of this construction and Fig.~\ref{fig:compAmpTNs} shows how $c^z$
feeds into the computation of $a(x)$.

Equation~\eqref{eq:ampLinComb} provides a natural interface to parallelize the computation.
Given a moderate number of removed qubits, the main computational effort lies in computing
the tensor network contraction $C(x, z)$ which benefits greatly from being done on
a GPU. We thus extended the logical algorithm such that $\{C(x,z)\}_{z \in \mathds{F}_2^{|C|}}$
gets computed by a pool of GPU workers. By removing more qubits the memory footprint
of the remaining tensor network contraction generally shrinks. This provides a useful
dial fit amplitude computations of large IQP circuits into given VRAM restrictions
by trading memory for more compute time. Also note that, each GPU worker can compute
multiple contractions in parallel as long as they fit into memory. The GPU pool primitive
also allows to easily distribute the amplitude computation over multiple GPUs or even
a full HPC cluster.

\minititle{Initialization and pre-computation}
\begin{figure}
    \includegraphics[width=\textwidth]{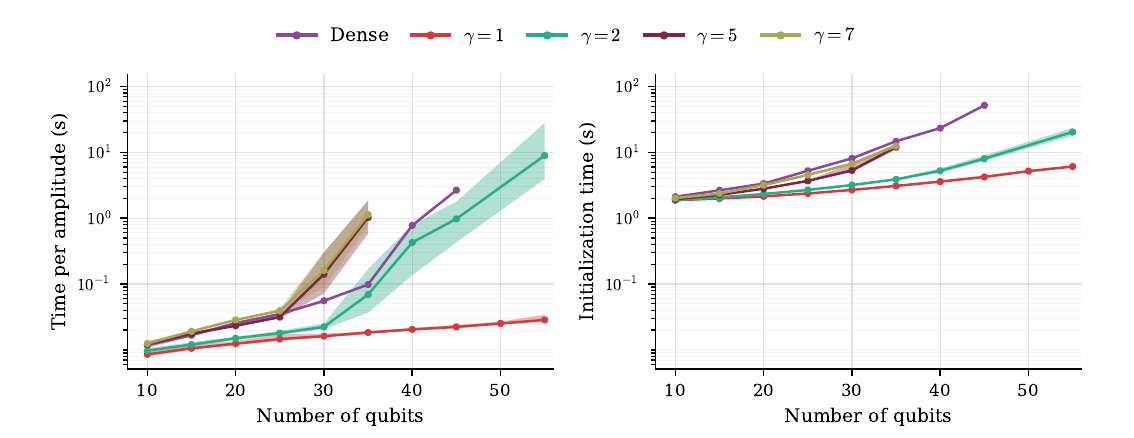}
    \caption{The data in Fig.~\ref{fig:ampBenchmark}, but this time plotted using a common time axis. This emphasizes the role of the pre-computation initialization step; although significant for each individual circuit, this cost is rapidly amortized with each subsequent amplitude calculation, especially for applications like sampling. For example, for all the large simulations that we have carried out, the largest initialization time observed was around 1 minute.} 
    \label{fig:initBenchmark}
\end{figure}

For repeated amplitude computations significant computational effort can be precomputed
in a once per circuit initialization step to avoid unnecessary repetitions. Figure~\ref{fig:initBenchmark} shows the significance of the computational effort moved to
the once per circuit initialization step.

We start by choosing the set of removed qubits $C$. This has a twofold purpose: 1)
By removing the right qubits from the circuits interaction graph the remaining tensor
network become trees or treelike and thus can be contracted significantly more efficient.
2) The memory requirement of the remaining tensor networks contraction shrinks with
more removed qubits. At the same time the number of contractions grows exponentially
in $|C|$. Hence, a sweet spot must be hit to 1) simplify the remaining tensor networks
enough and 2) reduce their memory requirement for them to fit VRAM limitations but
at the same time the exponential growth of the number of needed tensor network contractions
needs to be controlled. 

We chose a heuristic approach to achieve this trade-off: First we introduce a removal
order of qubits from the found FVS by sorting them according to their degree in the circuits interaction
graph (highest first). If the full circuit contraction already fits into memory we
don't remove any qubits. Otherwise, we keep removing qubits until the contraction
of the reduced tensor network fits into memory. To decide whether we match the memory
requirement we estimate the memory footprint of an optimized contraction path.

As Fig.~\ref{fig:compAmp} shows, the overall tensor network stays the same for different
bitstrings $x$ and removed qubit assignments $z$, only a few entries need to be updated.
Hence, after we heuristically set the set of removed qubits $C$ we saved them, the reduced
tensor network and the contraction path for later use (by the amplitude computation).

If we want to sample bitstrings with Bravyi's method, we also need to be able to compute
amplitudes of bitstring prefixes $\restr{x}{[1:k]}$. For this we compute a reduced
circuit by removing all gates that don't interact with $\restr{x}{[1:k]}$ before we pass it to the initialization process.

\end{document}